\documentclass[aps, pra,reprint, showpacs,nofootinbib,
superscriptaddress,10pt,floatfix,longbibliography]{revtex4-2}
\pdfoutput = 1
\usepackage[utf8]{inputenc}
\usepackage{amsmath, amssymb, braket, mathtools, amsthm}
\usepackage{nicematrix}
\usepackage[qm]{qcircuit}
\usepackage{graphicx}
\usepackage{ragged2e}
\usepackage[ruled,vlined]{algorithm2e}
\usepackage{bm}
\usepackage[normalem]{ulem}
\usepackage{physics}
\usepackage{hyperref}
\usepackage{orcidlink}
\usepackage[caption=false]{subfig} 
\usepackage{xcolor}     
\usepackage{microtype}
\usepackage{natbib}
\usepackage{ulem}
\usepackage{soul}
\usepackage{etoolbox}    
\AtBeginEnvironment{thebibliography}{%
  \sloppy
  \setlength\emergencystretch{1em}%
}
\AtEndEnvironment{thebibliography}{\fussy}

\allowdisplaybreaks
\SetKw{KwStep}{step}
\DeclarePairedDelimiter\floor{\lfloor}{\rfloor}
\DeclarePairedDelimiter\ceil{\lceil}{\rceil}

\newtheorem{theorem}{\bf Theorem}
\newtheorem{proposition}{\bf Proposition}

\newtheorem{lemma}{\bf Lemma}

\newcommand{\diag}{\operatorname{diag}}

\begin{document}

\title{Resource-Aware Optimization for Heralded GKP State Generators}

\author{Marc Fernández}
\email{marc.fernandez.martinez@upc.edu}
\affiliation{NaNoNetworking Center in Catalonia (N3Cat), Department of Computer Architecture, Universitat Politècnica de Catalunya (UPC), Barcelona, Spain}

\author{Rohit Sarma Sarkar\orcidlink{0000-0003-0747-2572}}
\affiliation{Indian Institute of Technology Kharagpur, West Bengal~721302, India}

\author{Santiago Rodrigo}
\affiliation{NaNoNetworking Center in Catalonia (N3Cat), Department of Computer Architecture, Universitat Politècnica de Catalunya (UPC), Barcelona, Spain}

\author{Carmen G. Almudéver\orcidlink{0000-0002-3800-2357}}
\affiliation{Computer Engineering Department, Universitat Politècnica de València (UPV), Valencia, Spain}

\author{Sergi Abadal\orcidlink{0000-0003-0941-0260}}
\affiliation{NaNoNetworking Center in Catalonia (N3Cat), Department of Computer Architecture, Universitat Politècnica de Catalunya (UPC), Barcelona, Spain}

\author{Eduard Alarcón}
\affiliation{NaNoNetworking Center in Catalonia (N3Cat), Department of Computer Architecture, Universitat Politècnica de Catalunya (UPC), Barcelona, Spain}

\begin{abstract}
Photonic quantum computers require non-Gaussian states, with Gottesman--Kitaev--Preskill (GKP) states being the leading encoding, and heralded generators are a widely studied method to prepare them. It was conjectured that the number of circuit parameters bounds the states these generators can produce, but proving when this bound is attained, and by which photon-number patterns, is still an open problem. It is also not known how the quality and rate of these generators translate into the cost of a quantum computer. In this paper, we give conditions under which a multimode non-Gaussian state generator produces a target state exactly, and these conditions lead to design rules for choosing the heralding pattern. When the target is out of reach, we compute the tradeoff between the quality of the state and its generation rate. Without losses, two control modes are enough to enter the fault-tolerance band. We then turn the optimal points into physical circuits, analyze their sensitivity to calibration errors, and estimate the components and runtime of a large-scale quantum computer built from them. The generators that minimize these resources have a quality of 6 to 7.5~dB, while the highest-quality designs cost three to four orders of magnitude more, as the cost is set by the heralding success probability. These results provide a methodology to design the non-Gaussian state generators of future photonic quantum computers, and show how to choose among them at the level of the whole machine.
\end{abstract}

\maketitle

\section{Introduction}

Continuous-variable (CV) optics is a candidate platform for scalable, fault-tolerant quantum computation~\cite{larsen2021, bourassa2021, aghaee2025}. The platform offers several advantages such as operating largely at room temperature, being compatible with optical fiber communication, enabling multiplexing naturally, and having deterministic Gaussian operations (squeezing, beamsplitters, and homodyne detection)~\cite{takeda2019}. 

Currently, in order to achieve universality and fault tolerance (FT) in photonic quantum computing, CV optics relies on the preparation of non-Gaussian resources, in particular Gottesman--Kitaev--Preskill (GKP) states. GKP states are hard to prepare in propagating light, because light-light non-linear interactions are weak. Coupled to matter, they have been prepared in trapped ions~\cite{fluhmann2018, fluhmann2019}, and superconducting circuits~\cite{campagne2020}. These platforms have been successful in generating GKP states with high squeezing, but converting them into propagating light is still an open problem~\cite{mirhosseini2020}. 

In propagating light, non-Gaussian states, including cat states and GKP states, have been prepared by heralding~\cite{konno2024, larsen2025, endo2025}. A Gaussian state of several modes is prepared deterministically, and counting the photons in some of its modes projects the rest onto a non-Gaussian state, which is kept only for the chosen photon-number pattern. Heralding is then probabilistic, and its success probability determines how often they can be produced. The first optical GKP states came at a rate of a few per second~\cite{konno2024}, far from the clock rate of an optical processor. Accepting several outcomes and correcting each one with a Gaussian operation raises the rate~\cite{takase2024, ismailzadeh2026}, but it does not raise the quality beyond that of the best single pattern. The single-pattern generator is the reference for these schemes, and for multi-stage ones such as breeding~\cite{vasconcelos2010, weigand2018, konno2024}.

Several works designed heralded generators for GKP states by optimizing the Gaussian circuit for a fixed photon pattern~\cite{tzitrin2020}, or by converting and combining heralded states with Gaussian operations~\cite{takase2023, winnel2023, renault2025a, renault2025b, takase2024, zheng2023}. Su et al.~\cite{su2019} described the output of these generators in general. They showed that the heralded state is a finite superposition of Fock states followed by a Gaussian unitary, described by a reduced set of circuit parameters, and conjectured that the number of these parameters bounds the number of independent coefficients of the output. They also proposed an algorithm that searches for the circuit that produces a target state. Later works gave a cleaner characterization of the output~\cite{hanamura2026, motamedi2026}, and showed that the remaining degrees of freedom can maximize the generation rate without changing the heralded state~\cite{fiurasek2025, fiurasek2026}. Hanamura et al. used this freedom to optimize the generators numerically~\cite{hanamura2026}, and Fiurášek wrote the probability optimization as a system of polynomial equations, with a single maximum in every case he studied~\cite{fiurasek2025, fiurasek2026}. 

Despite these advances, it is not known under which conditions a generator produces its target exactly, nor, when it does not, how the quality of its state trades against its success rate and the cost of a fault-tolerant quantum computer. Both questions are central to building photonic quantum computers at practical scales, as the answer to the first tells us which circuits and heralding patterns can reach a target before any numerical search. The answer to the second decides which generator is better to build. Since a photonic quantum computer consumes GKP states at every clock cycle, a design that delivers high-quality states at a very low rate can make the whole machine larger and slower.

In this work we address both questions for heralded generators of GKP states without displacements. First, we prove when the parameter count of Ref.~\cite{su2019} is attained, which gives three design rules for the heralding pattern. Second, we show that the heralding probability is log-concave in the logarithms of the control couplings, which splits its maximization into a concave problem and a search over the circuits that produce the target (see also Ref.~\cite{kuchar2026}). Third, when the target cannot be prepared exactly, we treat quality and success rate as two objectives, and compute the joint Pareto front together with the number of photons and optical modes that each point uses. Fourth, we turn the optimal points into physical circuits, test their robustness against calibration errors, and estimate the number of components and runtime of a large-scale photonic quantum computer built from them.

As a result, we find that only patterns that spread the detected photons across the measured modes attain the parameter count, and that in the circuit that heralds a given state most often, each control mode has on average as many photons as it heralds. With just $m=2$ control modes it is possible to generate GKP resource states within the fault-tolerance band of Ref.~\cite{marek2024}, which comes from considering optimistic and pessimistic scenarios with the FT threshold in Ref.~\cite{bourassa2021}. With up to 54 detected photons, quality-optimal circuits can achieve at least 8.09~dB of GKP squeezing (13.8~dB of symmetric effective squeezing, Sec.~\ref{sec:estimate}). The cost of building a large-scale photonic quantum computer is lowest for generators with 6 to 7.5~dB, and the highest-quality designs cost three to four orders of magnitude more, as their heralding probability is far lower.

The rest of the paper is organized as follows. Section~\ref{sec:setup} fixes the conventions, defines the generator family, and introduces the target states. Section~\ref{sec:reachability} gives the conditions for preparing a target exactly, and the design rules that follow from them. Sections~\ref{sec:below} and~\ref{sec:above} report the quality--rate Pareto fronts and the structure of the optimum. Section~\ref{sec:resources} maps the optimal points to physical circuits, studies their feasibility, and estimates the cost of a large-scale quantum computer built from these generators. Section~\ref{sec:discussion} discusses open questions and follow-up work. The appendices give details about the proofs, methods, simulations, and the effect of losses.

\section{Heralded preparation of non-Gaussian states}\label{sec:setup}

\begin{figure*}[tp]
    \centering
    \includegraphics[width=\linewidth]{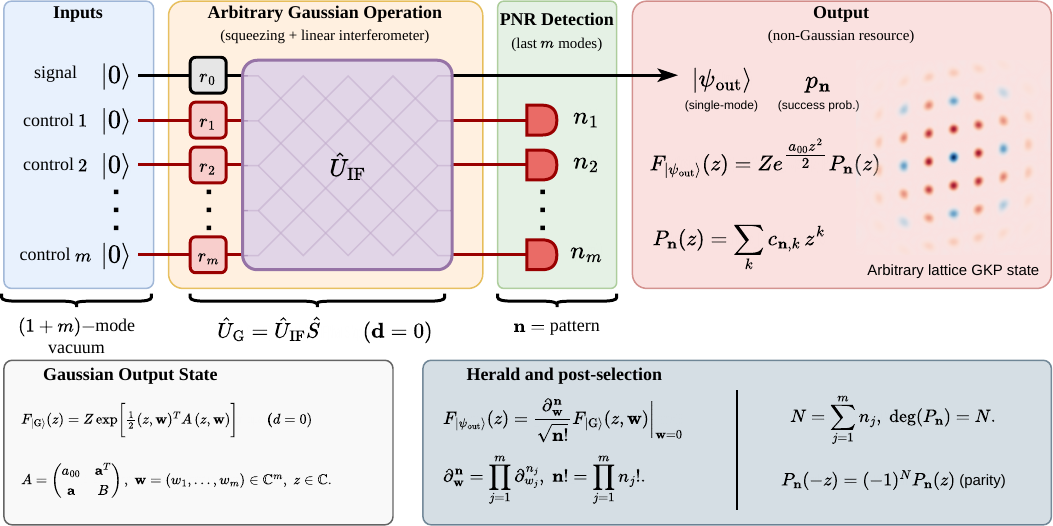}
    \caption{A $(1{+}m)$-mode heralded non-Gaussian state generator. A $(1{+}m)$-mode vacuum passes through a layer of single-mode squeezers and a linear interferometer, which together apply the Gaussian unitary $\hat U_G = \hat U_{\rm IF}\hat S$. The resulting pure Gaussian state, described by the Bargmann matrix $A$ (Eq.~\eqref{eq:gaussian_output}), has its $m$ control modes measured by PNR detectors. The detection pattern $\vb n$ heralds a non-Gaussian state $\ket{\psi_{\rm out}}$ on the signal mode: a core-state polynomial of degree equal to the number of detected photons, times a signal-only Gaussian envelope (Eq.~\eqref{eq:core_state_bargmann}).}
    \label{fig:generator}
\end{figure*}

In this section we review the description of heralded generators that we build on Refs.~\cite{su2019, hanamura2026, motamedi2026, fiurasek2025}. Our aim here is to write the heralded state and its heralding probability as functions of the circuit, and to find the minimal set of circuit parameters that describes the output. We focus on the heralded generation of non-Gaussian resource states shown in Fig.~\ref{fig:generator}. A pure Gaussian state on $(1{+}m)$ modes is prepared from squeezed vacuum and a linear interferometer, occupying one signal mode and $m$ control modes. The control modes are then measured in the Fock basis with photon-number-resolving (PNR) detectors, and a chosen outcome $\vb n = (n_1, \dots, n_m)$ heralds a non-Gaussian state on the unmeasured signal mode. Many optical state-preparation protocols follow this scheme, for instance Gaussian boson sampling~\cite{hamilton2017, lund2014, quesada2019-ex, su2019}, and generalized photon subtraction~\cite{takase2021}. Table~\ref{tab:notation} shows the notation used throughout the paper.
 
The total number of detected photons $N=\sum_j n_j$ fixes the stellar rank of the heralded state. The rest of this section follows Fig.~\ref{fig:generator} from left to right. Section~\ref{sec:bargmann} describes the Gaussian state of the circuit, Sec.~\ref{sec:heralding} applies the photon counting, and Sec.~\ref{sec:coefficients} gives the Fock coefficients of the heralded state. Section~\ref{sec:parameterization} shows that the state depends only on the shape coordinates of the circuit, while its radial amplitudes can change its heralding probability, and Sec.~\ref{sec:target} defines the target states and their quality. Our results start in Sec.~\ref{sec:reachability}.

\begin{table*}[tp]
    \begin{ruledtabular}
    \begin{tabular}{llll}
    \textbf{Symbol} & \textbf{Meaning} & \textbf{Dimension} & \textbf{Constraints} \\
    \hline
    $z$ & signal variable & $\mathbb{C}$ & \\
    $\vb w=(w_1,\dots,w_m)$ & control variables & $\mathbb{C}^m$ & \\
    $r_j$ & input squeezing & $\mathbb{R}_{\ge0}$ & finite \\
    $U_{\rm IF}$ & interferometer & $\mathbb{C}^{(1+m)\times(1+m)}$ & unitary \\
    $\hat U_G=\hat U_{\rm IF}\hat S$ & circuit Gaussian unitary & --- & \\
    $A$ & Bargmann matrix & $\mathbb{C}^{(1+m)\times(1+m)}$ & sym., $\lVert A\rVert<1$ \\
    $a_{00}$ & signal--signal entry & $\mathbb{C}$ & \\
    $\vb a=(a_1,\dots,a_m)$ & signal--control couplings & $\mathbb{C}^m$ & $a_j\neq0$ \\
    $B$ & control--control block & $\mathbb{C}^{m\times m}$ & symmetric \\
    $A'$ & core matrix & $\mathbb{C}^{(1+m)\times(1+m)}$ & $a_{00}=0$, $\lVert A'\rVert<1$ \\
    $Z$ & normalization & $\mathbb{C}$ & $|Z|^2=\det(I-A'^\dagger A')^{1/2}$ \\
    $m$ & number of control modes & $\mathbb{N}$ & \\
    $\vb n=(n_1,\dots,n_m)$ & heralding pattern & $\mathbb{N}^m$ & \\
    $N=\sum_j n_j$ & stellar rank & $\mathbb{N}$ & \\
    $\mu$ & paired-photon multi-index & $\mathbb{N}^m$ & $\mu\le\vb n$ \\
    $P_{\vb n}(z)$ & core polynomial & --- & degree $N$ \\
    $c_{\vb n,k}$ & polynomial coefficients & $\mathbb{C}$ & $k\le N,\,k\equiv N \pmod 2$ \\
    $[c]$ & output state & --- & up to norm. \\
    $\lVert c\rVert_w$ & weighted norm & $\mathbb{R}_{\ge0}$ & $\lVert c\rVert_w^2=\sum_k k!\,|c_{\vb n,k}|^2$ \\
    $s_{jl}=B_{jl}/(a_j a_l)$ & shape parameters & $\mathbb{C}$ & \\
    $d=m(m+1)/2$ & \# shape parameters & $\mathbb{N}$ & \\
    $u_j$ & radial log-variables & $\mathbb{R}$ &  \\
    $\Phi_{\vb n}$ & shape-to-state map & $\mathbb{C}^d\!\to\!\mathbb{C}^T$ & \\
    $T=\lfloor N/2\rfloor$ & free target coeffs & $\mathbb{N}$ & \\
    $d_{\rm fib}=d-T$ & fiber dimension & $\mathbb{N}$ & below saturation ($>0$) \\
    $\hat x,\hat p$ & signal quadratures & --- & $\hbar=1$ \\
    $\hat Q_0,\ \hat Q_V$ & GKP lattice operators & --- & \\
    $\hat V$ & signal Gaussian unitary, incl. displacements & --- & \\
    $\xi(\rho)$ & quality metric & $\mathbb{R}_{\ge0}$ & $\xi_{\rm dB}=-10\log_{10}\xi$ \\
    $\Pi_N$ & Fock cutoff projector & --- & levels $k \le N,\,k\equiv N\pmod2$ \\
    $\xi_{\min}(N)$ & quality floor & $\mathbb{R}_{\ge0}$ & \\
    $p_{\vb n}$ & heralding probability & $[0,1]$ & \\
    \end{tabular}
    \end{ruledtabular}
    \caption{\label{tab:notation}Notation used throughout the paper.}
\end{table*}

\subsection{Pure Gaussian states in Bargmann representation}\label{sec:bargmann}

We describe states in the Bargmann representation~\cite{vourdas2006}, which maps a pure state $\ket{\psi}$ to the function
\begin{equation} \label{eq:bargmann_definition}
    F_{\ket{\psi}}(z) = e^{\abs{z}^2/2}\braket{z^*}{\psi},
\end{equation}
with $\ket{z}$ a coherent state. A Fock state $\ket{k}$ maps to the monomial $z^k/\sqrt{k!}$, so the Fock expansion of a state becomes a Taylor series, and each Fock amplitude is a derivative at the origin,
\begin{equation} \label{eq:fock_derivative}
    \braket{k}{\psi} = \frac{1}{\sqrt{k!}}\,\partial^k_z F_{\ket{\psi}}(z)\big|_{z=0}.
\end{equation}
For several modes the same holds variable by variable. This is what turns a photon-number measurement into a set of partial derivatives in Sec.~\ref{sec:heralding}.
 
A pure $(1{+}m)$-mode Gaussian state has a Gaussian Bargmann function,
\begin{equation} \label{eq:multimode_gaussian_bargmann}
    F(\vb v) = Z\exp\!\pqty{\tfrac12 \vb v^TA\vb v + \vb v^T \vb\chi}\qc\vb v\in\mathbb{C}^{1+m},
\end{equation}
with $A$ a complex symmetric matrix, $\vb\chi$ the displacement vector, and $Z$ a normalization constant~\cite{motamedi2026}. In the generator of Fig.~\ref{fig:generator}, the matrix $A$ can be read off the circuit. A single-mode squeezed vacuum with squeezing $r_j$ has the Bargmann function $(\cosh r_j)^{-1/2}\exp(\tfrac12\tanh r_j\,z^2)$, up to the squeezing phase, so the squeezing layer contributes $\diag(\tanh r_j)$. The interferometer only mixes the variables linearly, as $\vb v\to U_{\rm IF}^T\vb v$, which gives
\begin{equation} \label{eq:takagi}
    A = U_{\rm IF}\,\diag(\tanh r_j)\,U^T_{\rm IF},    
\end{equation}
with the squeezing phases absorbed into $U_{\rm IF}$. This is the Takagi factorization of $A$~\cite{cariolaro2016}, where its singular values are $\tanh r_j<1$, so $\norm{A}<1$ for any finite squeezing, and $\norm{A}\to1$ only as one of the squeezers becomes infinite.
 
From here on we set $\vb\chi = 0$, since the target GKP states are parity eigenstates. Without displacements the Gaussian state has a definite total photon-number parity, which the heralded output inherits. Displaced inputs add $m$ parameters, but their outputs have no definite parity~\cite{su2019}. Splitting the variables into signal $z\in\mathbb{C}$ and control modes $\vb w\in\mathbb{C}^m$, the Gaussian state reads
\begin{equation} \label{eq:gaussian_output}
    F_{\ket{G}}(z,\vb w) = Z\exp\!\pqty{\frac12(z,\vb w)^TA(z,\vb w)},\; A=\pmqty{a_{00} & \vb a^T \\ \vb a & B}.
\end{equation}
The entry $a_{00}$ couples the signal to itself, $\vb a$ couples the signal to each control, and $B$ couples the controls with each other.

\subsection{Heralding and the core state}\label{sec:heralding}

The last layer of the generator is PNR detection. Projecting the control modes onto the pattern $\vb n$ applies Eq.~\eqref{eq:fock_derivative} to each control variable and leaves the signal in the state
\begin{align} \label{eq:core_state_bargmann}
    F_{\ket{\psi_{\rm out}}}(z) &= e^{\abs{z}^2/2}\pqty{\bra{z^*}\otimes\bra{\vb n}}\ket{G} \nonumber\\
    &= \frac{\partial^{\vb n}_{\vb w}}{\sqrt{\vb n!}}\,F_{\ket{G}}(z,\vb w)\Big\vert_{\vb w = 0} \nonumber\\
    &= Z\,e^{\frac{a_{00}}{2}z^2}\,P_{\vb n}(z),
\end{align}
with $\partial^{\vb n}_{\vb w} = \prod_{j=1}^m\partial^{n_j}_{w_j}$, and $\vb n! = \prod_{j=1}^mn_j!$. This state is not normalized, and its squared norm is the probability that the pattern $\vb n$ fires.
 
The term $e^{a_{00}z^2/2}$ comes from the signal-signal entry alone. It is a single-mode Gaussian envelope, which a Gaussian unitary on the signal can remove. Removing it does not only delete the exponential, because the same unitary also reshapes the polynomial. The net effect is to replace $A$ by a core matrix $A'$ with $a_{00}=0$ and
\begin{equation} \label{eq:schur_shift}
    \vb a \to \frac{\vb a}{\sqrt{1 - \abs{a_{00}}^2}}\qc B \to B + \frac{a_{00}^*}{1 - \abs{a_{00}}^2}\,\vb a\,\vb a^T,
\end{equation}
see Refs.~\cite{motamedi2026,fiurasek2025}. Since the removed unitary acts on the signal only, it changes neither the heralding probability nor the quality. From here on we work with $A'$, write its blocks without primes, and call $P_{\vb n}(z)$ the core-state polynomial, $F_{\ket{\psi_{\rm out}}}(z) = Z\,P_{\vb n}(z)$, with $Z$ now the normalization of the state with matrix $A'$.
 
With $a_{00}=0$, the degree of $P_{\vb n}(z)$ is $N=\sum_jn_j$. This degree is known as the stellar rank of the output~\cite{chabaud2020}. It counts the zeros of its Bargmann function, it cannot be increased by Gaussian operations alone~\cite{hahn2026}, and it lower-bounds the number of non-Gaussian operations (e.g., photon subtractions) needed to prepare the state. The detected photons are therefore the non-Gaussian resource of the generator.
 
The heralding probability is the squared norm of the output. Writing $P_{\vb n}(z) = \sum_k c_{\vb n, k}\,z^k$, Eq.~\eqref{eq:fock_derivative} gives the Fock amplitudes $\sqrt{k!}\,c_{\vb n, k}$, so
\begin{align} \label{eq:heralding_probability}
    p_{\vb n} &= \abs{Z}^2\,\norm{c}^2_w \qc \norm{c}^2_w = \sum_k k!\,\abs{c_{\vb n, k}}^2, \nonumber\\ 
    \abs{Z}^2 &= \det\!\pqty{I-A'{}^{\dagger}A'}^{1/2}.
\end{align}

\subsection{Output state Fock coefficients}\label{sec:coefficients}

The coefficients $c_{\vb n, k}$ follow from expanding Eq.~\eqref{eq:gaussian_output} with $a_{00}=0$ and keeping the terms in $\vb w^{\vb n}$. The exponent is quadratic, so the Gaussian state creates photons in pairs. A term $a_j z w_j$ creates one photon in the signal and one in control $j$, and a term $B_{jl}w_jw_l$ creates one in control $j$ and one in control $l$. Every detected photon is therefore paired with a signal photon or with another detected photon. Choosing how many photons $\mu_j\le n_j$ of each control are paired among the controls, and summing over the ways of pairing them, gives
\begin{equation} \label{eq:coeff_raw}
    c_{\vb n, k} = \sqrt{\vb n!}\sum_{\substack{\mu\le\vb n \\ \abs{\mu} = N-k}} \frac{\prod_j a_j^{\,n_j - \mu_j}}{(\vb n - \mu)!}\,\frac{\operatorname{haf}\pqty{B^{(\mu)}}}{\mu!},
\end{equation}
where $B^{(\mu)}$ repeats row and column $j$ of $B$ $\mu_j$ times, and the Hafnian sums over the perfect matchings of its indices~\cite{hamilton2017, quesada2019-ex}. The remaining $N-\abs{\mu}=k$ detected photons each come with one signal photon, fixing the power $z^k$.
 
Each index $j$ appears $\mu_j$ times in $B^{(\mu)}$, so writing $B_{jl}=a_ja_l\,s_{jl}$ factors one $a_j$ out of the Hafnian per paired photon. Together with $a_j^{\,n_j-\mu_j}$, coming from the unpaired photons, each term has the same prefactor $\vb a^{\vb n} = \prod_ja_j^{\,n_j}$, and Eq.~\eqref{eq:coeff_raw} simplifies to
\begin{equation} \label{eq:fock_coefficients}
    c_{\vb n,k} = \sqrt{\vb n!}\;\vb a^{\,\vb n}\sum_{\substack{\mu\le\vb n\\ \abs{\mu} = N-k}}\frac{\operatorname{haf}\pqty{s^{(\mu)}}}{(\vb n - \mu)!\,\mu!}\qc s_{jl} = \frac{B_{jl}}{a_ja_l}.
\end{equation}
 
From Eq.~\eqref{eq:fock_coefficients} we derive three properties of the output state.
\begin{enumerate}
    \item The Hafnian of an odd-sized matrix vanishes, so only even $\abs{\mu}$ contribute and $k\equiv N\pmod2$, which gives the output a definite parity.
    \item Only the term without paired photons, $\mu=0$, contributes to the highest power $z^N$, so $c_{\vb n, N} = \vb a^{\vb n}/\sqrt{\vb n!}$, which is non-zero whenever every control couples to the signal, $a_j\neq0$.
    \item Apart from the common prefactor $\vb a^{\vb n}$, the output depends only on the invariants $s_{jl}$.
\end{enumerate} 
As an example, take one control mode and the pattern $\vb n=(2)$. Then $A' = \spmqty{0 & a \\ a & b}$, the only shape parameter is $s = b/a^2$, and
\begin{align*}
    F_{\ket{\psi_{\rm out}}}(z) &= \frac{Z}{\sqrt2}\,\partial_w^2\,e^{azw + \frac b2 w^2}\Big|_{w=0} \\ 
    &= \frac{Z}{\sqrt2}\pqty{a^2z^2+b} = Z\,\frac{a^2}{\sqrt2}\pqty{z^2+s}.
\end{align*}
Reading off the powers of $z$, $c_{(2),2}=a^2/\sqrt2$ and $c_{(2),0}=a^2s/\sqrt2$. In Eq.~\eqref{eq:fock_coefficients} the first comes from $\mu=0$, where no detected photon is paired, and the second from $\mu=(2)$, where the two detected photons pair with each other, and $\operatorname{haf}\spmqty{s & s \\ s & s}=s$.

\subsection{Minimal parameterization}\label{sec:parameterization}

Equation~\eqref{eq:fock_coefficients} shows that the circuit affects the output through two kinds of coordinates: the $d=m(m+1)/2$ shape parameters $s_{jl}$, one for each pair $j\le l$ of control modes, and the $m$ radial amplitudes $a_j$~\cite{hanamura2026}. A per-mode rescaling $a_j\to x_ja_j$ at fixed $s_{jl}$, i.e., $B_{jl}\to x_jx_lB_{jl}$, multiplies every output Fock coefficient by the same factor $\prod_jx_j^{\,n_j}$. It leaves the physical state unchanged, moving only the normalization, that is, the heralding probability~\cite{su2019, fiurasek2025, hanamura2026}. It follows that the output state depends only on the $d$ shape coordinates, while the radial amplitudes affect only the \emph{yield}, from here on defined as the rate of successful GKP resource state generation $\propto p_{\vb n}$.

\begin{figure*}
    \centering
    \includegraphics[width=\linewidth]{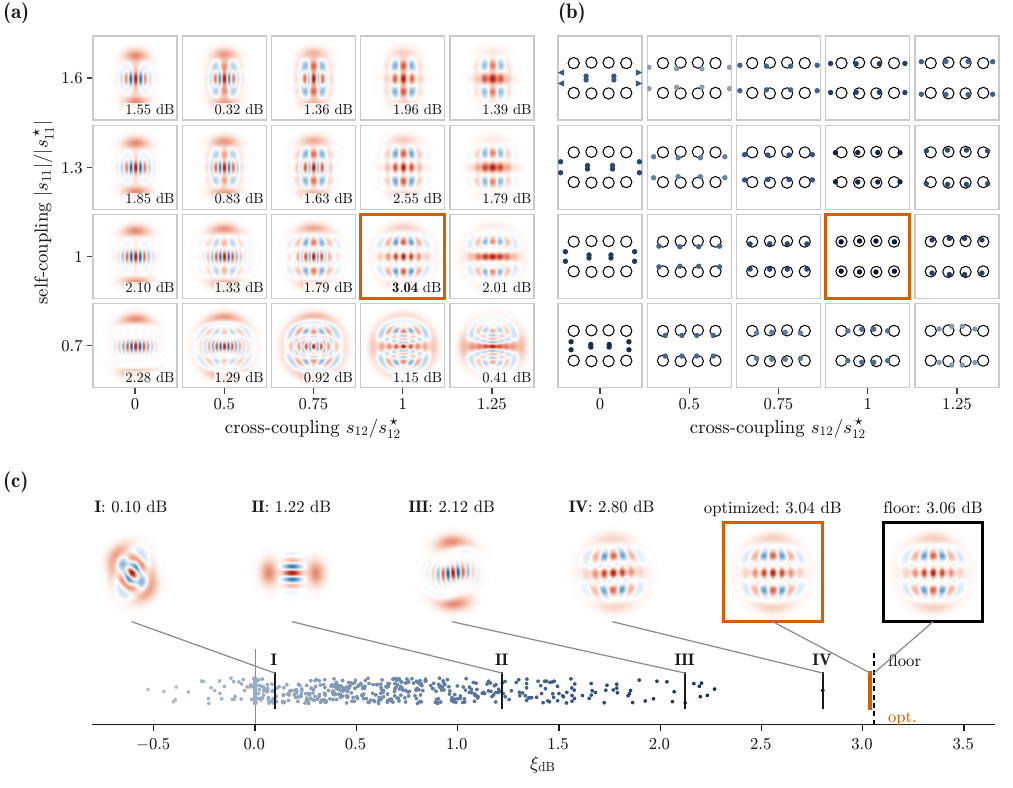}
    \caption{Shape sweep for $m=2$ control modes and $\vb n = (4,4)$ ($N=8$), with $s_{11} = s^*_{22}$, $s_{12}$ real. (a) Wigner functions for swept self-coupling $s_{11}$ and cross-coupling $s_{12}$, given relative to the optimal circuit (orange square); each state shows its own quality $\xi_{\rm dB}$. Ref.~\cite{hanamura2026} shows the same kind of map for a single control mode. (b) Zeros of the core polynomial $P_{\vb n}(z)$ for the same sweep; open circles are the zeros of the floor state. (c) Quality of 800 random circuits with input squeezing uniform in $0{-}15$~dB and a random interferometer, heralded on $\vb n = (4,4)$ and ordered by quality. States \textbf{I}--\textbf{IV} are the median, the 90th and 99th percentile and the best sample, respectively. The optimal and floor states are in the orange and black squares.}
    \label{fig:wigner_sweep}
\end{figure*}
 
The quality of the output is a function of the shape alone, and the radials are left to maximize the probability once the shape is fixed. We will see in Sec.~\ref{sec:resources} that every shape is realizable by a physical circuit, as the constraint $\norm{A'}<1$ can always be met by choosing the radial amplitudes, so squeezing is traded off against yield and never affects the set of reachable states.

\subsection{Target states and quality}\label{sec:target}

The target resource is a GKP grid state, so the quality of a heralded state is how close it sits to that grid. Following Ref.~\cite{marek2024}, we quantify closeness with the rectangular-lattice operator
\begin{equation} \label{eq:rectangle_lattice_operator}
    \hat Q_0 = 2\sin^2\!\pqty{\hat x\,\tfrac{\sqrt{\pi}}{2}}
             + 2\sin^2\!\pqty{\hat p\,\sqrt{\pi}},
\end{equation}
written in the convention $\hbar=1$. The operator $\hat Q_0$ vanishes on an ideal grid. This definition is extended to a general lattice through a Gaussian unitary $\hat V$ on the signal, including displacements, $\hat Q_V = \hat V^\dagger \hat Q_0 \, \hat V$. We define the quality of a state as the minimum over all of them,
\begin{equation} \label{eq:quality_metric}
    \xi(\rho) = \min_{\hat V}\Tr\!\bqty{\rho\,\hat V^\dagger \hat Q_0\,\hat V}.
\end{equation}
Since $\hat Q_0 = 2-\cos(\sqrt\pi\,\hat x) - \cos(2\sqrt\pi\,\hat p)$, each cosine is the real part of a displacement operator $\hat D(\alpha)$, and displacing the lattice only rotates the phase of $\ev*{\hat D(\alpha)}$. The minimum over displacements is then
\begin{equation} \label{eq:quality_metric_displacements}
    \xi(\rho) = \min_{\substack{\alpha_1, \alpha_2 \\ \Im(\alpha_1^*\alpha_2) = \pi}} \bqty{2 - \abs*{\ev*{\hat D(\alpha_1)}} - \abs*{\ev*{\hat D(\alpha_2)}}},
\end{equation}
where $\alpha_1$ and $\alpha_2$ are the two lattice vectors at a fixed cell area, so the minimum is over the aspect, shear and orientation of the lattice. We report the quality in decibels, $\xi_{\rm dB} = -10\log_{10}\xi$.
 
This minimization makes $\xi$ invariant under any Gaussian unitary on the signal mode. It is the same freedom removed in the core state when we set $a_{00}=0$. The output of the generator has the parity of $N$, so at fixed rank the best it can aim for is the ground state of $\Pi_N\hat Q_V\Pi_N$, minimized over the lattice~\cite{marek2024}, with $\Pi_N$ the projector onto the Fock levels $k\le N$ with $k\equiv N\pmod2$. We call these the floor states, with quality $\xi_{\min}(N)$, and they are the targets the generator aims for. In decibels the floor is the highest quality that a stellar rank allows, so it corresponds to the top curve of our plots. Without the parity restriction, a similar construction is done in Ref.~\cite{provaznik2026} and it is used to certify the stellar rank of a state.

Figure~\ref{fig:wigner_sweep} shows how the shape parameters from Sec.~\ref{sec:parameterization} affect the output. We take $m=2$ and $\vb n = (4,4)$, and sweep the self-coupling $s_{11}$ and the cross-coupling $s_{12}$ with $s_{22}=s_{11}^*$, $s_{12}$ real. Without cross-couplings $s_{12}=0$, the zeros of $P_{\vb n}(z)$ lie close to the real line, and the states resemble squeezed cat states. As $s_{12}$ grows, the zeros leave this line and arrange into a two-dimensional pattern close to that of the floor state. The optimal circuit, found by minimizing $\xi$, comes very close to the floor state at $N=8$. Random circuits rarely get close to the floor (Fig.~\ref{fig:wigner_sweep}(c)), and even the best of the 800 samples falls short of the optimum. Getting close to the target requires an optimization over the shape, which we develop in the following sections.

\section{Reachable states and the saturation bound}\label{sec:reachability}

Section~\ref{sec:setup} reduced a generator to its shape coordinates and the output to a polynomial. In this section we write a map between the two, derive its degrees of freedom, and use its Jacobian to test, pattern by pattern, whether a target can be produced exactly. When it cannot, the same analysis shows which condition fails, leading to a set of structural design rules.

\subsection{The shape to state map}\label{sec:map}

The output of a generator is the vector $[c]$ of its core polynomial. Only the coefficients with $k\equiv N\pmod2$ are non-zero, and the top coefficient never vanishes. Dividing by it fixes the normalization and leaves
\begin{equation} \label{eq:target_coords}
    v_t = \frac{c_{\vb n, N-2t}}{c_{\vb n, N}}\qc t = 1,\dots,T\qc T = \floor{N/2},
\end{equation}
so the physical state is a point $\vb v\in\mathbb{C}^T$. The ratio cancels the prefactor $\sqrt{\vb n!}\,\vb a^{\vb n}$ of Eq.~\eqref{eq:fock_coefficients}. Read photon by photon, $v_t$ adds up all the ways of choosing $t$ disjoint pairs among the $N$ detected photons, each pair weighted by the shape coordinate $s_{jl}$ of its two modes, so $v_t$ is a polynomial of degree $t$ in $s_{jl}$. The circuit therefore acts as the polynomial map
\begin{equation} \label{eq:state_map}
    \Phi_{\vb n}:\mathbb{C}^d\to\mathbb{C}^T\qc \vb s = (s_{jl})_{j\le l}\mapsto \vb v(\vb s),
\end{equation}
from its $d=m(m+1)/2$ shape coordinates to the $T$ coefficients of its output. Its Jacobian $J_{\vb n} = \partial\vb v/\partial\vb s$ is a $T\times d$ matrix, whose rank is the same at almost every shape and can only drop where some determinant vanishes. We call this common value the rank of the pattern. It counts the independent directions in which the circuit can move its output.

A target is a point in the same space. The floor states of Sec.~\ref{sec:target} are defined as ground states, i.e., as vectors of Fock amplitudes. Equation~\eqref{eq:fock_derivative} turns these amplitudes into polynomial coefficients, and Eq.~\eqref{eq:target_coords} into a point $\vb v^\star$. A circuit then produces the target when $\vb v^\star$ lies in the image of $\Phi_{\vb n}$.

\subsection{The saturation bound}\label{sec:saturation}
 
Comparing the $d$ shape parameters with the $T$ output coefficients gives a first condition for reaching a target exactly, and it holds for every pattern.
 
\begin{theorem}[Saturation bound]\label{thm:saturation}
    Consider a $(1{+}m)$-mode generator without displacements whose control modes all couple to the signal. Up to a Gaussian unitary on the signal mode, a generic core state of stellar rank $N$ and parity $(-1)^N$ is heralded exactly by some pattern if and only if
    \begin{equation} \label{eq:saturation_bound}
        \floor{N/2}\le\tfrac{m(m+1)}{2}.
    \end{equation}
    Generic means outside a set of lower dimension. More precisely, the best pattern has rank equal to $\min(T,d)$,
    \begin{equation}\label{eq:maximum_rank}
        \boxed{\max_{\abs{\vb n} = N} \operatorname{rank}J_{\vb n} = \min\pqty{\floor{\tfrac{N}{2}}, \tfrac{m(m+1)}{2}}}
    \end{equation}
\end{theorem}
The upper bound is a count of dimensions, and it was conjectured in Ref.~\cite{su2019}. Reference~\cite{fiurasek2026} noticed that for two control modes, the parameters match the coefficients at $N=6$ and 7. The content of the theorem is that the count is attained for every $m$ and $N$. We find a pattern of rank $\min(T,d)$ for every $N$ and $m=2$ control modes by hand in Prop.~\ref{prop:two_modes}. For any $m$, the proof is given in App.~\ref{app:proofs}.

Photons and modes are not interchangeable, and a target of higher rank needs more modes, not only more photons. The proof builds one pattern of maximal rank for every $N$, but other patterns can fall short, and the next subsection gives a test for each of them.

\subsection{Certifying reachability}\label{sec:certificate}

Whether the $d$ coordinates are independent is a question about the rank of $J_{\vb n}$. If the rank is $T$, the map covers a whole neighbourhood of an output, and the reachable states fill $\mathbb{C}^T$ up to a set of lower dimension. We will refer to such a pattern as \emph{full-rank}. If the rank stays below $T$, the reachable states will form a thin surface and a generic target is missed. In that case, we refer to the pattern as \emph{deficient}.

The Jacobian has a closed form. Since the state depends only on the shape, we can set $a_j=1$ and $B=\vb s$ in Eq.~\eqref{eq:gaussian_output}. Differentiating the Gaussian with respect to $s_{jl}$ brings down a factor $w_jw_l$ (or $\tfrac12 w_j^2$ for $j=l$), which removes one photon from mode $j$ and one from mode $l$,
\begin{equation} \label{eq:derivative_identity}
    \begin{dcases}
        \pdv{P_{\vb n}}{s_{jl}} = \sqrt{n_j\,n_l}\;P_{\vb n - \vb e_j - \vb e_l}, & \text{if}\;j\ne l, \\
        \pdv{P_{\vb n}}{s_{jj}} = \frac12\sqrt{n_j(n_j-1)}\;P_{\vb n - 2\vb e_j}, & \text{if}\;j=l,
    \end{dcases}
\end{equation}
with $\vb e_j$ the unit vector of mode $j$. Each column of $J_{\vb n}$ is therefore the coefficient vector of the output for a reduced pattern with two fewer photons. Its entries are polynomials in $\vb s$ with rational coefficients, so the rank test is exact, as a $T\times T$ minor of $J_{\vb n}$ that is non-zero at one shape is non-zero at almost every shape.

To compute the rank by hand, we use two identities. The first is the output of a single mode, where a photon added to a mode already holding $k$ photons either stays unpaired, which brings a factor $z$, or pairs with one of the $k$, bringing the self-coupling $s$ in $k$ ways. Writing $\mathcal H_k = \mathcal H_k(z;s)$, the single-mode output is therefore the Hermite-type polynomial
\begin{equation}\label{eq:hermite}
    \mathcal H_{k+1} = z\,\mathcal H_k + k\,s\,\mathcal H_{k-1}\qc \mathcal H_0 = 1,\;\mathcal H_1 = z
\end{equation}
where $\mathcal H_2 = z^2 + s$ is the example of Sec.~\ref{sec:coefficients}. Read backwards, multiplying by $z$ moves the Hermite index one step up or down, $z\mathcal H_k = \mathcal H_{k+1} - k\,s\,\mathcal H_{k-1}$. The second identity concerns an uncoupled mode, with $s_{jl}=0$ for every $l\ne j$. Then, the photons of mode $j$ only pair among themselves, and the output is $\mathcal H_{n_j}(z;s_{jj})$ times the output of the other modes.

\begin{proposition}[Two control modes]\label{prop:two_modes}
    For $m=2$ and every $N$, some pattern has rank $\min(T,3)$.
\end{proposition}
\begin{proof}
    For $N\le5$ the target has $T\le2$ coefficients. The patterns $(1,1)$ and $(2,1)$ have one non-zero column. For $\vb n = (2,2)$, the output is $P_{(2,2)}(z)\propto z^4+v_1z^2+v_2$, where
    \begin{equation*}
        v_1 = s_{11}+4s_{12}+s_{22}\qc v_2 = s_{11}s_{22}+2s_{12}^2,
    \end{equation*}
    and the Jacobian with respect to $(s_{11},s_{12},s_{22})$ is
    \begin{equation*}
        J_{(2,2)} = \pmqty{1 & 4 & 1\\ s_{22} & 4s_{12} & s_{11}}.
    \end{equation*}
    The determinants of its three $2\times2$ blocks, $4(s_{12}-s_{22})$, $s_{11}-s_{22}$ and $4(s_{11}-s_{12})$, vanish together only on the line $s_{11}=s_{12}=s_{22}$, so away from it the rank is 2, and the same holds for $(3,2)$.

    For $N\ge6$ we take $\vb n=(n_1,2)$, with $n_1=N-2$, at the shape $s_{12}=s_{22}=0$. Mode 2 is uncoupled and $\mathcal H_b(z;0) = z^b$, so every output factorizes as $P_{(a,b)}\propto z^b\,\mathcal H_a(z;s_{11})$. By Eq.~\eqref{eq:derivative_identity} the columns of $s_{11}$, $s_{12}$ and $s_{22}$ are, up to constants, $z^2\mathcal H_{n_1-2}$, $z\,\mathcal H_{n_1-1}$ and $\mathcal H_{n_1}$. After moving the factors $z$ inside, in the basis $(\mathcal H_{n_1},\mathcal H_{n_1-2},\mathcal H_{n_1-4})$ they read
    \begin{equation*}
        \pmqty{1 & 1 & 1 \\ -(2n_1-3)\,s_{11} & -(n_1-1)\,s_{11} & 0 \\ (n_1-2)(n_1-3)\,s_{11}^2 & 0 & 0},
    \end{equation*}
    with determinant $(n_1-1)(n_1-2)(n_1-3)\,s_{11}^3$, non-zero for $n_1\ge4$ and $s_{11}\ne0$. The rank is then 3 for every $N\ge6$.
\end{proof}
\noindent Two control modes therefore produce a generic target at every $N$ up to saturation, $N\le7$, and above it all three shape coordinates act.

At saturation the Jacobian becomes square, e.g., $3\times3$ for $\vb n=(3,3)$, and the certificate is a single determinant.

\subsection{Deficient pattern conditions}\label{sec:failures}

Besides the saturation bound, two properties remove parameters even when $T\le d$.
 
\begin{lemma}[Active coordinates]\label{lem:activation}
    The cross coordinate $s_{jl}$ ($j\ne l$) is active if and only if $n_j, n_l\ge1$, and the diagonal coordinate $s_{jj}$ is active if and only if $n_j\ge2$.
\end{lemma}
\begin{proof}
    The coordinate $s_{jl}$ weighs the pairs formed by one photon of mode $j$ and one of mode $l$. If no such pair exists, i.e., $n_j=0$ or $n_l=0$ for $j\ne l$, or $n_j<2$ for $j=l$, the reduced pattern of Eq.~\eqref{eq:derivative_identity} has a negative entry and the column vanishes. Otherwise the column is the output of the reduced pattern, whose top coefficient is non-zero.
\end{proof}
\noindent In other words, a mode heralded on a single photon has no photon pair to spend on its own squeezing $s_{jj}$. It is \emph{insufficient}, and the pattern keeps only $d_{\rm eff} = \binom{m}{2} + \#\{j:n_j\ge2\}$ coordinates active. Reference~\cite{fiurasek2026} made this observation for the pattern $(5,1)$.

\begin{lemma}[Concentrated modes]\label{lem:concentration}
    For every mode $j$, $\operatorname{rank}J_{\vb n}\le N-n_j+1$.
\end{lemma}

\begin{proof}
    Let $j=1$, and let $\tilde N=N-n_1$ be the number of photons detected outside mode 1. Sort the pairings of the outside photons: each one is unpaired, paired with another outside photon, or paired with a photon of mode 1. Fix these choices, with $i$ outside photons paired into mode 1 and $l$ of them unpaired. The remaining $n_1-i$ photons of mode 1 pair among themselves, and summing over those pairings gives $\mathcal H_{n_1-i}(z;s_{11})$, so
    \begin{equation*}
        P_{\vb n}(z)\propto\sum_{i+l\le\tilde N}C_{il}\,z^l\,\mathcal H_{n_1-i}(z;s_{11}),
    \end{equation*}
    where $C_{il}$ collect the other coordinates and do not depend on $s_{11}$. Moving the factors $z$ inside with Eq.~\eqref{eq:hermite}, and writing $\mathcal H_k$ for $\mathcal H_k(z;s_{11})$, only the indices from $n_1-\tilde N$ to $N$ appear, in steps of two, and the top one with weight one,
    \begin{equation*}
        P_{\vb n}(z)\propto\mathcal H_N+c_1\,\mathcal H_{N-2}+\dots+c_{\tilde N}\,\mathcal H_{N-2\tilde N}.
    \end{equation*}
    The output depends on the $d$ shape coordinates only through the $\tilde N+1$ numbers $s_{11},c_1,\dots,c_{\tilde N}$, so the rank of $J_{\vb n}$ is at most $\tilde N+1$.
\end{proof}
\noindent A detector that collects most of the photons turns the generator into a single-mode Hermite source, and each photon detected outside it adds at most one direction.

\begin{figure}[tbp]
    \centering
    \includegraphics[width=\linewidth]{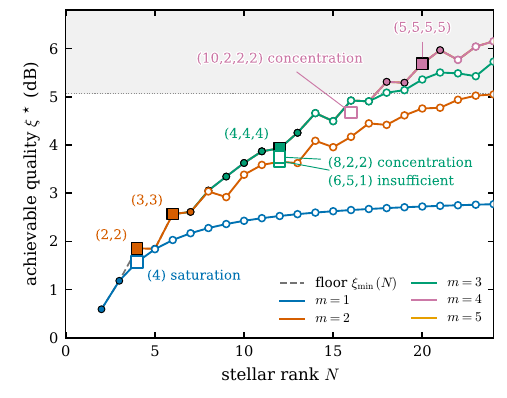}
    \caption{Achievable quality $\xi^\star(m,N)$ versus stellar rank $N$ for generators with $m=1,\dots,5$ control modes, together with the quality floor $\xi_{\min}(N)$ (dashed gray line). Each curve follows the floor up to its saturation line and separates from it above (open white markers). Square markers correspond to the patterns of Table~\ref{tab:certificates}: full-rank patterns (filled) reach the floor, deficient ones (open) fall short of it. The shaded region marks where fault-tolerance becomes possible, from 5.06~dB~\cite{marek2024}.}
    \label{fig:reachability}
\end{figure}

These three conditions combine into a single bound on the rank. 
\begin{proposition}[Rank law]~\label{prop:ranklaw}
    For every heralding pattern $\vb n$,
    \begin{equation} \label{eq:rank_law}
        \operatorname{rank}J_{\vb n}\le\min\pqty{\floor{N/2},\; d_{\rm eff},\; N-n_{\max}+1}.
    \end{equation}
\end{proposition}
\noindent The bound follows from Theorem~\ref{thm:saturation} and Lemmas~\ref{lem:activation}--\ref{lem:concentration}. With single-photon modes, a group of detectors that holds most of the photons can lower the rank further (App.~\ref{app:certificates}). For $m\le5$ and $n_j\ge2$, the bound is an equality at or below saturation, and the Jacobian verifies it pattern by pattern. Table~\ref{tab:certificates} lists representative cases, and Fig.~\ref{fig:reachability} shows what each result means for the quality. The floor does not improve with every photon. A generator without displacements fixes the parity of its output, and the best even and odd states alternate in quality.

\begin{table}[tbp]
    \begin{ruledtabular}
    \begin{tabular}{ccccccl}
    $m$ & $\vb n$ & $T$ & $d_{\rm eff}$ & $\tilde N+1$ & rank & failure \\
    \hline
    1 & $(4)$ & 2 & 1 & 1 & $1 < 2$ & saturation \\
    2 & $(2,2)$ & 2 & 3 & 3 & $2 = 2$ & --- \\
    2 & $(3,3)$ & 3 & 3 & 4 & $3 = 3$ & --- \\
    3 & $(4,4,4)$ & 6 & 6 & 9 & $6 = 6$ & --- \\
    3 & $(6,5,1)$ & 6 & 5 & 7 & $5 < 6$ & insufficient \\
    3 & $(8,2,2)$ & 6 & 6 & 5 & $5 < 6$ & concentration \\
    4 & $(10,2,2,2)$ & 8 & 10 & 7 & $7 < 8$ & concentration \\
    4 & $(5,5,5,5)$ & 10 & 10 & 16 & $10 = 10$ & --- \\
    \end{tabular}
    \end{ruledtabular}
    \caption{Jacobian certificates for representative patterns. The columns $T$, $d_{\rm eff}$, and $\tilde N + 1$ are the bounds of Proposition~\ref{prop:ranklaw}, with $\tilde N=N-n_{\max}$; ``rank'' is the exact rank of $J_{\vb n}$ at a random integer shape. Deficient patterns fail the condition in the last column.}
    \label{tab:certificates}
\end{table}

\subsection{Structural design rules}\label{sec:rules}
 
The three bounds of Proposition~\ref{prop:ranklaw} translate into three design rules for choosing the heralding pattern:
\begin{enumerate}
    \item Herald at least two photons in every mode, $n_j\ge2$, so all shape coordinates are active (Lemma~\ref{lem:activation}). This rule is necessary at and near saturation, where we need every coordinate. Below that, the extra active coordinates help maximize the heralding probability.
    \item Keep the detector with the most photons within the limit of Lemma~\ref{lem:concentration}, $n_{\max}\le N+1-r$, with $r$ the rank we need. For a target at or below saturation, $r=\floor{N/2}$ and the limit is $n_{\max}\le\ceil{N/2}+1$, which binds even below saturation. Above saturation no pattern produces a generic target, and we only need every shape coordinate to act, $r=d$, which allows much more unbalanced patterns.
    \item To hit a target exactly, stay at or below saturation, $\floor{N/2}\le m(m+1)/2$ (Theorem~\ref{thm:saturation}).
\end{enumerate}
In short, the rules ask for patterns that spread the photons across the modes. For $m\le5$, every pattern that follows the three rules is full-rank, so the generator prepares a generic target, and Sec.~\ref{sec:below} shows that this includes the floor state.
 
The saturation line divides the rest of the paper into two regimes. At saturation and below it, the target is prepared exactly, the quality is fixed at the floor, and only the yield is left to optimize. Above it, no pattern produces a generic target, and quality becomes a variable that is numerically optimized together with the yield, giving a quality--yield Pareto front.

\section{Below saturation}\label{sec:below}

In this section, we find, among all the circuits that produce the floor state, the one that heralds it most often.

\begin{figure*}[tp]
    \centering
    \includegraphics[width=\linewidth]{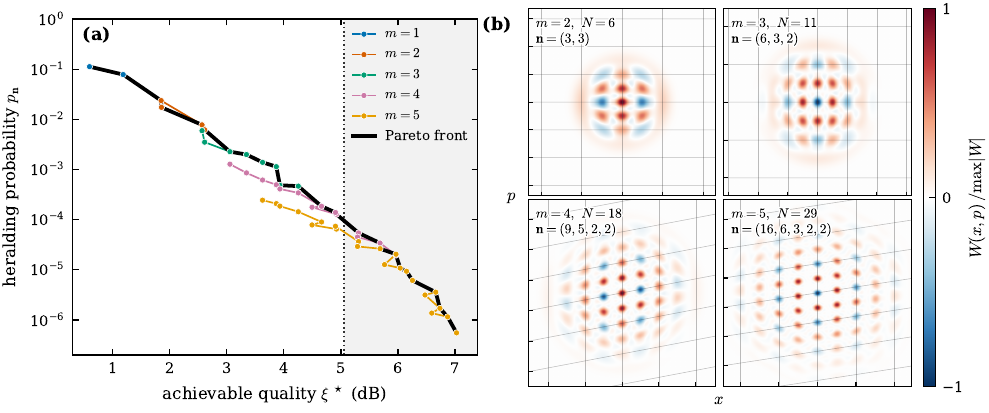}
    \caption{Below-saturation front. (a) Best heralding probability $p_{\vb n}$ against the quality $\xi_{\rm dB}$ for generators with $m=1,\dots,5$ control modes. Along each curve the stellar rank $N$ increases up to its saturation line, and every point sits at the floor quality $\xi_{\min}(N)$. The black line is the Pareto front over all $m$. The shaded region marks where FT becomes possible, from 5.06~dB~\cite{marek2024}. (b) Wigner functions $W(x,p)$ (normalized) of four representative floor states, each with the pattern that reaches it. The gray lines follow the optimal lattice of each state, one period apart.}
    \label{fig:below_saturation_front}
\end{figure*}

\subsection{Quality is the floor}\label{sec:floor}

\begin{proposition}[Achievable quality equals the floor]\label{prop:quality_free}
    For every full-rank pattern at or below saturation, no circuit does better than the floor, and its circuits come arbitrarily close to it in quality. The best achievable quality is $\xi_{\min}(N)$.
\end{proposition}
\noindent After removing the signal envelope, every output lives in the Fock levels of parity $N$ up to $N$, where no state can be better than the floor. For a full-rank pattern, the image of $\Phi_{\vb n}$ is dense, and states close to the floor have a similar quality, so the qualities of its circuits come arbitrarily close to $\xi_{\min}(N)$. To show that the floor state itself is attained, we solve $\Phi_{\vb n}(\vb s) = \vb v^\star$ numerically for every pattern with $m\le5$ that follows the design rules, and each solution matches the floor state to numerical precision (App.~\ref{app:certificates}).

The shapes that produce the floor state form the \emph{fiber} $\Phi_{\vb n}^{-1}(\vb v^\star)$. Below saturation, the fiber is a smooth manifold of dimension $d_{\rm fib}$ wherever the Jacobian is full rank, with
\begin{equation}\label{eq:fiber_dim}
    d_{\rm fib} = d - \floor{N/2}.
\end{equation}
Every shape on the fiber gives an identical state, and they differ only in the heralding probability~\cite{su2019}. For the pattern $\vb n = (2,2)$ of Sec.~\ref{sec:certificate}, three shape coordinates fix two numbers, so the resulting fiber is a curve.

At saturation the fiber has no dimension, $d_{\rm fib}=0$, and it reduces to a finite set of shapes. The target fixes the shape, and only the radial amplitudes $a_j$ remain free to optimize~\cite{fiurasek2025}. Below saturation, $d_{\rm fib}>0$, and the leftover degrees of freedom join $a_j$ for maximizing the yield.

\subsection{Maximizing the yield}\label{sec:yield}

Since the radial amplitudes only change the normalization, the best yield at the floor is a nested maximization over the shapes that produce the target and, at each of them, over the radial amplitudes,
\begin{equation}\label{eq:nested_yield}
    p^\star_{\vb n} = \max_{\vb s\in\Phi_{\vb n}^{-1}(\vb v^\star)}\;\max_{\vb u}\;p_{\vb n}(\vb s,\vb u),
\end{equation}
where $u_j$ is the logarithm of the coupling strength of control $j$, and the inner maximum runs over the physical circuits, $\norm{A'}<1$.

Reference~\cite{fiurasek2026} showed that the optimal radial amplitudes solve a system of polynomial equations, and that when a target below saturation leaves some of the shape parameters free, the target conditions can be added to those equations as constraints through Lagrange multipliers. Working from that formulation, we found that the two maximizations of Eq.~\eqref{eq:nested_yield} can be split. In logarithmic coordinates $\vb u$, the inner solve is concave, with a single maximum per shape, so only the outer search over the fiber remains.

\begin{lemma}[Radial log-concavity]\label{lem:radial}
    For a pattern with $n_j\ge1$ in every control mode, at fixed shape $\log p_{\vb n}$ is strictly concave in the radial variables $u_j$. Its unique maximum is the circuit whose mean photon number in each control mode equals the heralded pattern, $\ev*{\hat n_j} = n_j$.
\end{lemma}
Reference~\cite{kuchar2026} proves the same result, also for sources with displacements. The condition $\ev*{\hat n_j}=n_j$ is the extremal equation of Ref.~\cite{fiurasek2026} written in logarithmic variables. For a single control it is the optimum of a two-mode squeezed source~\cite{quesada2019-sim}. Concavity also tells us it has a single solution, and it lies inside the physical region, since $p_{\vb n}$ vanishes both when a control mode is switched off and at the boundary $\norm{A'}\to1$.

Lemma~\ref{lem:radial} says that the Gaussian circuit behaves like a detector behind a source of adjustable brightness, in every control mode at once. The probability of counting exactly $n$ photons is largest when the source delivers $n$ photons on average. The optimal circuits make the heralded pattern the average outcome of measurement.

\subsection{Outer optimization}\label{sec:fiber}
 
The outer maximization of Eq.~\eqref{eq:nested_yield} has no such structure. Along the fiber the yield is non-convex and has several local maxima. In this case, we maximize it numerically and report each yield as a converged lower bound (App.~\ref{app:methods}). Whether the global maximum can be certified without such a search remains an open problem.

Figure~\ref{fig:below_saturation_front}(a) shows, for each $m$ and each rank $N$ up to the saturation line, the best heralding probability at the floor quality. Since the quality is the floor, all generators of the same rank have the same quality, and they differ only in yield.
 
At equal quality, the generator with the fewest control modes that still prepares the target takes the front. As long as every control detects photons, extra modes do not help below saturation, and they lower the yield.
 
Within a fixed $m$, the highest yield usually comes from unbalanced patterns, i.e., one detector collecting more photons than the rest while staying within the limit of Lemma~\ref{lem:concentration}.
 
The optimal radial amplitudes also fix the circuit. Through Eq.~\eqref{eq:takagi}, they set how much input squeezing each point of the front requires.

\section{Above saturation}\label{sec:above}

Since the quality is flat around its minimum, just above saturation the circuits still get close to the floor, and the gap opens gradually as $N$ grows. The question then becomes how close to the floor a circuit can get, and what that costs in heralding probability.

\subsection{Approximating the floor}\label{sec:approximation}

We write $\xi_{\vb n}(\vb s)$ for the quality, Eq.~\eqref{eq:quality_metric}, of the state heralded by the pattern $\vb n$ at shape $\vb s$. The \emph{achievable quality} of a generator with $m$ control modes at rank $N$ is the best quality over all its patterns and shapes,
\begin{equation} \label{eq:achievable_quality}
    \xi^\star(m,N) = \min_{\abs{\vb n}=N}\;\min_{\vb s}\;\xi_{\vb n}(\vb s)\;\ge\;\xi_{\min}(N),
\end{equation}
where $\vb n$ runs over the patterns of $m$ modes with $N$ photons. At and below saturation, the bound is an equality. Above it, the gap is the price of the coordinates that the circuit lacks to fix the output coefficients. We compute $\xi^\star(m,N)$ with a multistart search over the patterns allowed by the design rules of Sec.~\ref{sec:rules}, and every reported value comes from an explicit circuit. Above saturation, the optimum therefore lies between the best circuit we find and the floor.

The achievable quality keeps improving above saturation because the degree of the core polynomial keeps growing. Every detected photon adds one zero to the Bargmann function of the output, and the GKP floor states arrange their zeros on a two-dimensional grid. The circuit places $N$ zeros but only has $d$ shape coordinates to optimize their positions, so the circuit states follow the floor less and less closely as $N$ grows (Fig.~\ref{fig:reachability}).

For $m=1$, the core polynomial is the Hermite polynomial of Eq.~\eqref{eq:hermite}, $P_{(N)}(z)=\mathcal H_N(z;s)$~\cite{hanamura2026}, whose zeros all lie on one line through the origin. A Gaussian unitary on the signal acts on this polynomial as a Gaussian smoothing, a rescaling and a shift, and all three keep the zeros on a line. No choice of frame in Eq.~\eqref{eq:quality_metric} can turn them into a two-dimensional grid, and the $m=1$ curve flattens soon after saturation. This is the case of Lemma~\ref{lem:concentration}, where a single Hermite source has no other mode to adjust it. In general, any generator with $m$ control modes flattens in the same way with many photons, at a quality level that rises with the number of modes (App.~\ref{app:methods}).

\subsection{Quality and probability tradeoff}\label{sec:optimization}

Reference~\cite{fiurasek2026} maximizes the heralding probability for a fixed target state, which is the right problem whenever the target can be reached. Above saturation, the shape sets both figures of merit. There is no longer a family of shapes producing the same state, and moving the shape to raise the heralding probability also moves the quality. We therefore fix a quality budget $\xi_b$ and look for the best $p_{\vb n}$ that respects it,
\begin{equation}\label{eq:budget_yield}
    p^\star_{\vb n}(\xi_b) = \max_{\vb s\,:\;\xi_{\vb n}(\vb s)\le\xi_b}\;\max_{\vb u}\;p_{\vb n}(\vb s,\vb u).
\end{equation}
Below saturation, with $\xi_b=\xi_{\min}(N)$, the allowed shapes form the fiber and Eq.~\eqref{eq:budget_yield} reduces to Eq.~\eqref{eq:nested_yield}. Above saturation, no shape satisfies the budget $\xi_b<\xi^\star(m,N)$, and at $\xi_b=\xi^\star(m,N)$ only the quality-optimal shapes remain. Relaxing the budget opens up more shape directions for maximizing the heralding probability. Lemma~\ref{lem:radial} holds at any $\vb s$, so the probability inner optimization stays exact.

\subsection{The joint Pareto front}\label{sec:joint_front}

For every pattern allowed by the design rules, we keep its circuits of highest quality, and solve Eq.~\eqref{eq:budget_yield} at a set of budgets below them.
 
Every point of the front is an explicit circuit, so a better search could only move the front up. We compute the front for $m\le4$. Extended to $N=80$, the quality of generators with $m=2$ and $m=3$ still rises (App.~\ref{app:methods}), so the values we report are the best within our range and not the limits of the generators.

\begin{figure}[tbp]
    \centering
    \includegraphics[width=\linewidth]{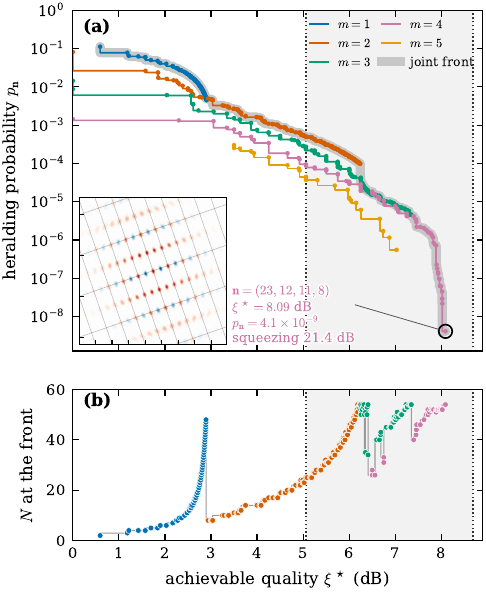}
    \caption{Joint quality--yield front. (a) Best heralding probability $p_{\vb n}$ against the quality $\xi_{\rm dB}$, for generators with $m=1,\dots,4$ control modes (coloured curves, $m=5$ only below saturation), and the joint front over all of them (thick gray line). The inset shows the Wigner function of the highest-quality state, heralded by $\vb n = (23,12,11,8)$, with its quality, heralding probability and input squeezing. (b) Stellar rank $N$ of each point on the joint front, coloured by $m$. The shaded region is the fault-tolerance band of Ref.~\cite{marek2024}.}
    \label{fig:joint_pareto_front}
\end{figure}

The joint front collects the best circuits in all $m$, i.e., a point belongs to it if no other circuit we find has both a better quality and a higher yield. Figure~\ref{fig:joint_pareto_front}(a) shows the front together with the best yield of each $m$ at every quality, and Fig.~\ref{fig:joint_pareto_front}(b) the modes $m$ and stellar rank $N$ that each point of the front spends.
 
Among all circuits of a given quality, the one that produces the floor state below saturation uses the fewest photons, but it heralds less often than a circuit above saturation. The reason is that staying below saturation requires more modes, and each added mode lowers the yield, while a generator with fewer modes can reach the same quality above saturation, with more photons, and herald more often. Without a squeezing cap, the front is almost entirely above saturation, and at almost every quality it is held by the smallest $m$ with that quality. In Fig.~\ref{fig:joint_pareto_front}(b), $N$ increases steeply while one $m$ holds the front, the steepest being $m=1$, where extra photons buy almost no quality. Just above the limit of $m=2$ (6.24~dB) the front is held by circuits with $m=3$ modes, with patterns such as (38,12,2), where the third detector counts only a few photons.
 
The fault-tolerance band estimated in Ref.~\cite{marek2024} is shaded in Fig.~\ref{fig:joint_pareto_front}. Every generator with $m\ge2$ crosses the optimistic estimate of FT (5.06~dB). For $m=2,3$ the crossing only happens above saturation, so entering the band does not require the floor state. No generator in the computed range crosses the pessimistic estimate (8.69~dB), which only the floor itself crosses, at the largest ranks. The fault-tolerance band itself is treated as a reference, rather than a threshold for a single design. It assumes GKP noise alone~\cite{marek2024, bourassa2021}, and loss moves the threshold~\cite{tzitrin2021, noh2020}.
 
Each circuit of the front has its own input squeezing, most of them above the 15~dB measured in continuous-wave light~\cite{vahlbruch2016}.

\section{Resources: feasibility, synthesis, estimation}\label{sec:resources}

Sections~\ref{sec:reachability} to~\ref{sec:above} gave, for every generator, its highest quality and its highest yield at each quality. The joint front left one question open, whether the extra photons pay off in the full architecture. In this section we map each point of the front down to its circuit, with its input squeezing and its sensitivity to imperfections. Then, we study the implications of the generators on the full-stack architecture with a simple resource estimation framework, in which we count the optical components that a large-scale photonic quantum computer needs, as well as the time they run.

\subsection{From front to circuit}\label{sec:circuit}

A point of the front corresponds to a pattern $\vb n$, a shape $\vb s$ and the optimized radials $\vb u^\star$. Together they fix the core matrix $A'$, with $a_j=e^{u^\star_j}$, $B_{jl}=a_ja_l\,s_{jl}$ and $a_{00}=0$. As in Ref.~\cite{su2019}, the physical circuit follows from the Takagi factorization of Eq.~\eqref{eq:takagi}, which exists for every complex symmetric matrix,
\begin{equation} \label{eq:circuit_takagi}
    A'= U_{\rm IF}\,\diag(\tanh r_0,\dots,\tanh r_m)\,U_{\rm IF}^T.
\end{equation}
The singular values of $A'$ give the $1{+}m$ input squeezings $r_j$~\cite{braunstein2005}, $r_{\rm dB}=10\log_{10}e^{2r_j}$ in decibels, and the unitary $U_{\rm IF}$ is the interferometer. The largest squeezing is fixed by the norm, $r_{\rm peak} = \operatorname{artanh}\norm{A'}$.

The interferometer is then decomposed into beamsplitters and phase shifters. A unitary on $1{+}m$ modes needs $m(m+1)/2$ beamsplitters, which can be arranged in a triangular or a rectangular mesh~\cite{reck1994, clements2016}. Both use the same number of elements, but the rectangular mesh has depth $1{+}m$ instead of $2m{-}1$ and balances all optical paths, so we will take it as the reference layout. A generator with $m$ control modes therefore uses $1{+}m$ squeezers, $m(m+1)/2$ beamsplitters and $m$ PNR detectors.

This circuit decomposition is not unique. In addition to the layout of the mesh, the heralded state is defined up to a Gaussian unitary on the signal. Restoring a non-zero $a_{00}$ through the inverse of Eq.~\eqref{eq:schur_shift} gives a different matrix $A$ with the same heralding probability and the same quality, but with different singular values~\cite{fiurasek2025, fiurasek2026, motamedi2026}. In other words, the squeezing can be rearranged between the inputs of the generator and its signal output. For each state we take the circuit with the least peak squeezing among them, and every squeezing and cap we report refers to it.

\subsection{Squeezing as a constraint}\label{sec:squeezing}

As we mentioned in Sec.~\ref{sec:parameterization}, limiting the squeezing to $r_j\le r_{\max}$ is a bound on the singular values of the matrix $A$ of the circuit, and it does not constrain the state. The shape coordinates are invariant to damping and rotations, and damping all the controls takes $\norm{A}\to0$~\cite{hanamura2026}, so every shape has a circuit below any cap. Reference~\cite{fiurasek2026} already includes a bound on the squeezing in the maximization of the heralding probability, through a Lagrange multiplier. Here, we apply the constraint to the probability maximization as in Eq.~\eqref{eq:capped_yield}.

\begin{figure*}[tp]
    \centering
    \includegraphics[width=\linewidth]{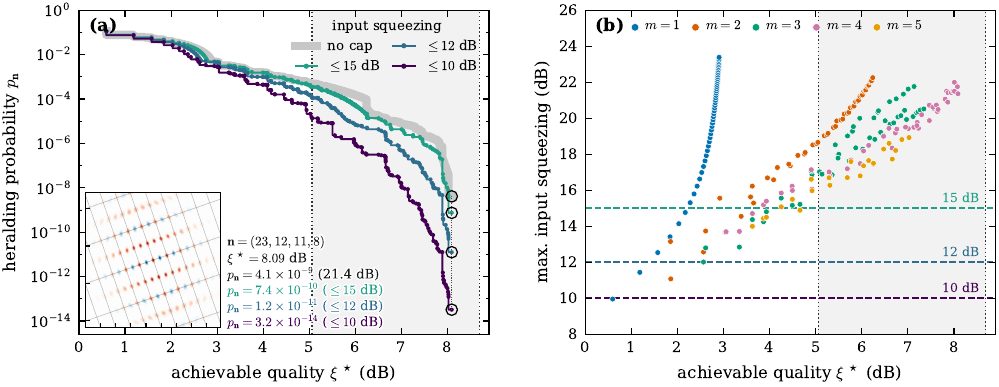}
    \caption{Input squeezing of the optimal circuits. (a) Joint Pareto front without a squeezing cap (gray), and with caps of 15~dB (teal), 12~dB (blue), and 10~dB (purple). The inset shows the highest-quality state, $\vb n = (23,12,11,8)$, at the different caps. Its quality is unchanged, and its heralding probability drops as the cap tightens. (b) Largest input squeezing of the highest-quality circuit at each $(m,N)$ against its quality, with the caps of (a) as dashed lines.}
    \label{fig:feasibility}
\end{figure*}

The cap lowers the yield instead. At fixed shape and fixed $a_{00}$, the capped circuits still form a convex region in $\vb u$~\cite{kuchar2026}. Dividing $A$ by $\tanh r_{\max}$ rescales the signal mode together with the control modes, and in the rescaled variables the normalizable circuits follow the argument in Lemma~\ref{lem:radial}. The heralding probability does not depend on $a_{00}$, and at each $a_{00}$ its maximization is a concave problem,
\begin{equation}\label{eq:capped_yield}
    p^\star_{\vb n}(\vb s;r_{\max}) = \max_{\vb u,\,a_{00}\,:\;\norm{A(\vb s,\vb u,a_{00})}\le\tanh r_{\max}}\;p_{\vb n}(\vb s,\vb u),
\end{equation}
with a single solution. If the mean-matching optimal circuit respects the cap, nothing changes. Otherwise the solution sits on the cap, with couplings weaker than optimal, and the heralded pattern becomes a rarer outcome.

Every output coefficient carries one factor $a_j$ per photon detected in mode $j$, so damping all the couplings by a common factor $x<1$ lowers $\norm{c}^2_w$ as $x^{2N}$. Thus, the probability drops with $N$, so the cap is cheap for the low-rank circuits, and expensive for the high-rank ones.

Figure~\ref{fig:feasibility} shows both effects. In Fig.~\ref{fig:feasibility}(a) the capped fronts reach the same qualities as the uncapped one but at a lower heralding probability, and the gap opens towards the high-quality end where the stellar rank is largest. The inset follows a single state across the caps. Figure~\ref{fig:feasibility}(b) shows the largest input squeezing of the best circuit at each $(m,N)$ without a cap. It grows with the quality, and every circuit inside the fault-tolerance band needs more than 15~dB.

\subsection{Sensitivity to imperfections}\label{sec:sensitivity}

A point on the Pareto front is an optimized circuit, and its design and resources are now explicit. Before quantifying its cost, we ask whether such a circuit can be experimentally realized to the precision it needs, or whether the optimum sits in a narrow valley that a small calibration error can destroy. We answer this question by computing how the quality $\xi^\star$ and heralding probability $p_{\vb n}$ change under small perturbations of the circuit parameters, and which parameters they are most sensitive to.

\begin{figure*}[tp]
    \centering
    \includegraphics[width=\linewidth]{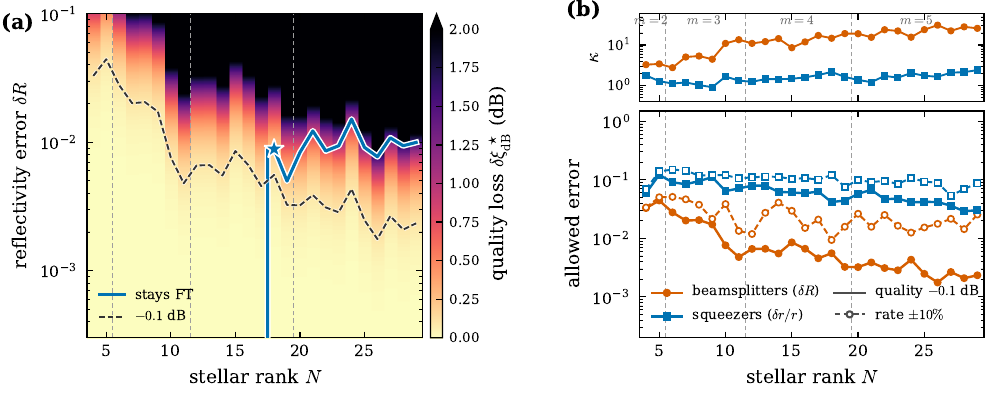}
    \caption{Sensitivity of both figures of merit to calibration errors. (a) Quality drop of the floor circuits, $\xi_{\min}(N)$, under independent errors in the beamsplitter angles, given as $\delta R$. The dashed line marks a drop of 0.1~dB, and the blue line bounds the region where the quality is above 5.06~dB (bottom right). (b) Allowed error for up to $-0.1$~dB of quality (solid) and $\pm10\%$ of $p_{\vb n}$ (dashed), for the beamsplitters ($\delta R$) and the squeezers ($\delta r/r$). A $\delta R = 10^{-2}$ is an error of 10~mrad on the angle, and $\delta r/r=10^{-2}$ is 0.15~dB on a 15~dB squeezer. The top strip shows the condition number $\kappa$ of each parameter group, the root-mean-square change of the state per unit error of the group.}
    \label{fig:sensitivity_analysis}
\end{figure*}

Below saturation the two figures of merit respond very differently. The quality sits at the floor, which is a minimum of $\xi$ over all states of rank $N$, so its first derivative vanishes in every direction, and a defect $\delta\lambda$ changes it only at second order. The yield responds at first order, but only to defects that change the state.

Figure~\ref{fig:sensitivity_analysis} shows the quality of the floor circuits against independent random errors on every beamsplitter angle and every squeezer. An angle error $\delta\theta$ changes the reflectivity $R=\cos^2\theta$ of a beamsplitter by $\delta R=\abs{\sin2\theta}\delta\theta$, which is largest at $R=1/2$, and the squeezers get relative errors $\delta r/r$. For each group we find the error at which the quality drops by 0.1~dB, and the one at which $p_{\vb n}$ changes by 10\%, both small changes of the resource cost of Sec.~\ref{sec:estimate} (App.~\ref{app:sensitivity}).

Even though the quality only changes at second order, it is the quality that sets the precision. In Fig.~\ref{fig:sensitivity_analysis}(b) its allowed errors (solid) lie below those of the yield (dashed) for every circuit. The allowed errors shrink as $N$ grows and follow the condition number $\kappa$ of each group (top strip), which measures how far the errors of the group move the state. From $N=14$ on, a quality drop of 0.1~dB allows beamsplitter errors of $2{-}9\times10^{-3}$ and squeezer errors of $3{-}7\%$. Before calibration, fabrication leaves beamsplitter errors of about $2\%$~\cite{bandyopadhyay2021}, above these tolerances. Calibration algorithms for rectangular meshes reduce the phase errors to about 1~mrad in simulations, that is $\delta R$ below $10^{-3}$~\cite{alexiev2021}, and fiber interferometers give access to arbitrary phases with errors of a few mrad~\cite{roztocki2021}. The squeezing of a programmable photonic processor has been estimated to be within $1\%$~\cite{madsen2022}. The circuits therefore need a calibrated mesh, and their squeezers are already within reach.

Above saturation, the designs of Table~\ref{tab:resource_designs} sit at the best quality of their pattern, which drops at second order too. They need beamsplitter angles within 0.7 to 4~mrad for a quality drop of 0.1~dB and, under a 12~dB cap, squeezers within 0.05 to 0.24~dB for $\pm10\%$ of $p_{\vb n}$ (Table~\ref{tab:tolerances}).

\subsection{Resource estimate}\label{sec:estimate}

Here we quantify the cost of the generators at the scale of a full computation. We ask whether the generator that minimizes the cost of the machine is the one with the highest quality, and how the optimal design changes under hardware limits, such as a cap on the squeezing. 

\begin{table}[tbp]
    \begin{ruledtabular}
    \begin{tabular}{lll}
    Parameter & Value & Source \\
    \hline
    Logical qubits $Q_{\rm L}$ & 230 & \cite{beverland2022} \\
    Logical time steps $C_{\rm L}$ & $1.5\times10^{5}$ & \cite{beverland2022} \\
    Logical error budget & $9.7\times10^{-12}$ & \cite{beverland2022} \\
    Fit prefactor $C$ & 0.08816 & this work \\
    Fit exponent $\beta$ & 2.396 & this work \\
    Fit offset $\gamma$ & 1.944 & this work \\
    Threshold $\sigma_{\rm th}$ ($\xi_{\rm th}$) & 0.2080 (5.18~dB) & this work \\
    Largest code distance & 199 & choice \\
    Clock rate $f_{\rm clock}$ & 1 MHz & \cite{hummatov2023} \\
    Squeezing caps & none, 15~dB, 12~dB & \cite{vahlbruch2016} \\
    On-demand failure $\delta$ & $10^{-3}$ & choice \\
    \end{tabular}
    \end{ruledtabular}
    \caption{Parameters of the resource estimate. The algorithm is the quantum-dynamics application of Ref.~\cite{beverland2022}, encoded in the rotated surface code. The fit of Eq.~\eqref{eq:logical_error} comes from our simulation (App.~\ref{app:threshold}).}
    \label{tab:resource_params}
\end{table}

\begin{table*}[tp]
    \begin{ruledtabular}
    \begin{tabular}{lclcclcccc}
    Cap & $m$ & Design & $\xi_{\rm dB}$ & $N$ & $\vb n$ & $p_{\vb n}$ & Squeezing (dB) & $d_{\rm c}$ & $K$ (s) \\
    \hline
    no cap & 2 & optimum = max. quality & 6.23 & 54 & (38,16) & $9.9\times10^{-5}$ & 22.3 & 31 & $\mathbf{8.3\times10^{10}}$ \\
     & 3 & resource optimum & 7.19 & 52 & (34,9,9) & $6.6\times10^{-6}$ & 22.0 & 15 & $2.3\times10^{11}$ \\
     & 3 & max. quality & 7.35 & 54 & (23,23,8) & $4.5\times10^{-6}$ & 20.5 & 15 & $3.4\times10^{11}$ ($\times1.5$) \\
     & 4 & resource optimum & 7.45 & 42 & (24,12,3,3) & $3.4\times10^{-6}$ & 20.5 & 13 & $4.2\times10^{11}$ \\
     & 4 & max. quality & 8.09 & 54 & (23,12,11,8) & $4.1\times10^{-9}$ & 21.4 & 11 & $2.1\times10^{14}$ ($\times508$) \\
    15 dB & 2 & resource optimum & 6.01 & 44 & (30,14) & $4.8\times10^{-5}$ & 15.0 & 39 & $\mathbf{3.4\times10^{11}}$ \\
     & 2 & max. quality & 6.24 & 54 & (38,16) & $2.1\times10^{-5}$ & 15.0 & 31 & $4.0\times10^{11}$ ($\times1.2$) \\
     & 3 & resource optimum & 6.66 & 40 & (26,7,7) & $6.1\times10^{-6}$ & 15.0 & 21 & $6.8\times10^{11}$ \\
     & 3 & max. quality & 7.35 & 54 & (23,23,8) & $1.2\times10^{-6}$ & 15.0 & 15 & $1.3\times10^{12}$ ($\times1.9$) \\
     & 4 & resource optimum & 6.56 & 26 & (16,6,2,2) & $1.2\times10^{-5}$ & 15.0 & 23 & $6.7\times10^{11}$ \\
     & 4 & max. quality & 8.09 & 54 & (23,12,11,8) & $7.4\times10^{-10}$ & 15.0 & 11 & $1.2\times10^{15}$ ($\times1.7\times10^{3}$) \\
    12 dB & 2 & resource optimum & 5.81 & 37 & (26,11) & $1.2\times10^{-5}$ & 12.0 & 53 & $3.5\times10^{12}$ \\
     & 2 & max. quality & 6.24 & 54 & (38,16) & $4.4\times10^{-7}$ & 12.0 & 31 & $1.8\times10^{13}$ ($\times5.3$) \\
     & 3 & resource optimum & 6.16 & 30 & (17,7,6) & $4.0\times10^{-6}$ & 12.0 & 33 & $4.1\times10^{12}$ \\
     & 3 & max. quality & 7.35 & 54 & (23,23,8) & $2.6\times10^{-8}$ & 12.0 & 15 & $5.7\times10^{13}$ ($\times14$) \\
     & 4 & resource optimum & 6.56 & 26 & (16,6,2,2) & $3.8\times10^{-6}$ & 12.0 & 23 & $\mathbf{2.1\times10^{12}}$ \\
     & 4 & max. quality & 8.09 & 54 & (23,12,11,8) & $1.2\times10^{-11}$ & 12.0 & 11 & $7.0\times10^{16}$ ($\times3.3\times10^{4}$) \\
    \end{tabular}
    \end{ruledtabular}
    \caption{Marked designs of Fig.~\ref{fig:resource_estimation}(a): the cheapest generator (resource optimum) and the highest-quality one, for each $m$ and squeezing cap. $\vb n$ is the heralding pattern, the squeezing is taken from the least peak squeezing circuit, $d_{\rm c}$ the code distance and $K$ the component-time of Eq.~\eqref{eq:generator_time}. The factor in parentheses is the component-time relative to the resource optimum of the same $m$ and cap; the cheapest generator at each cap is in bold.}
    \label{tab:resource_designs}
\end{table*}

\begin{figure*}[tp]
    \centering
    \includegraphics[width=\linewidth]{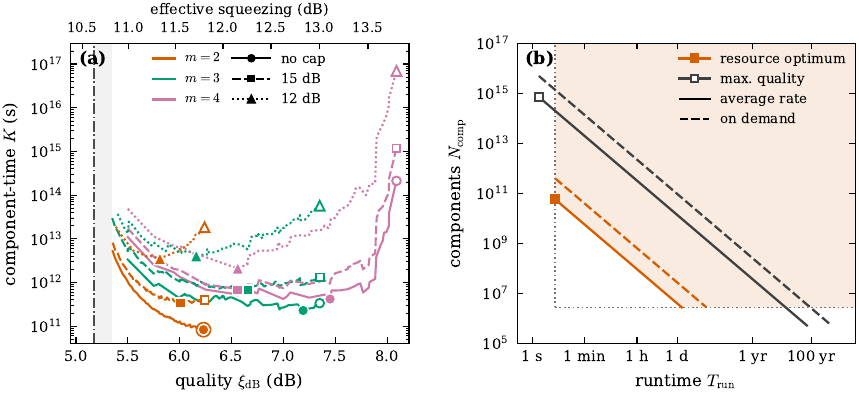}
    \caption{Resource estimate for the algorithm of Table~\ref{tab:resource_params}. (a) Component-time $K$ against the quality for generators with $m=2$, 3 and 4 control modes, without a squeezing cap (solid) and with caps of 15~dB (dashed) and 12~dB (dotted). Circles, squares, and triangles mark the designs without a cap, at 15~dB and at 12~dB. Filled markers are the resource optimum of each curve, and open markers are the maximum-quality design (Table~\ref{tab:resource_designs}). The vertical line is the threshold $\xi_{\rm th}$. No design is selected in the shaded region, as next to the threshold the code distance exceeds the largest one we allow. (b) Number of components against the runtime for the cheapest design at the 15~dB cap, the $m=2$ generator with pattern (30,14), and for the maximum-quality design, the $m=4$ generator with pattern (23,12,11,8), with states delivered at the average rate (solid) or on demand (dashed). The dotted lines mark the shortest runtime allowed by the clock rate and the smallest machine for the cheapest design, with one generator per site. The shaded region is reachable with it.}
    \label{fig:resource_estimation}
\end{figure*}

\begin{figure}[tbp]
    \centering
    \includegraphics[width=\linewidth]{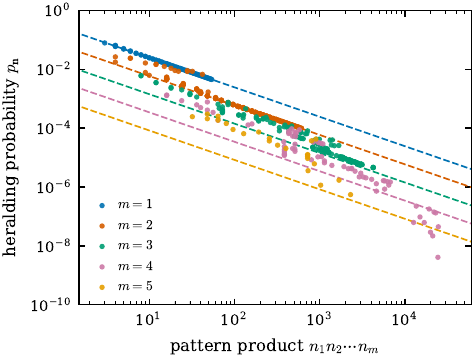}
    \caption{Heralding probability against the detection pattern product $n_1n_2\cdots n_m$, for the designs on the fronts without a squeezing cap and with quality above 1~dB ($m=5$ below saturation only). Dashed lines: the product law $p_{\vb n}=\prod_jc/n_j$ of independent detectors with $c=e^{-1/2}/\sqrt{2\pi}\simeq0.24$, one line per $m$.}
    \label{fig:probability_scaling}
\end{figure}

The model is a resource count in the style of Ref.~\cite{beverland2022}. The algorithm fixes the number of logical qubits $Q_{\rm L}$, the number of logical time steps $C_{\rm L}$ and the logical error budget per qubit per step. The error-correcting code turns that target into a code distance $d_{\rm c}$, which depends on the quality of the GKP states. The generator front then turns this quality into a heralding probability. A better-quality generator needs a smaller code, and a worse one heralds more often.

The generators are connected via a multiplexing network to boost their rates~\cite{bourassa2021}, in order to supply the GKP qubits to a cluster state, assumed to be a Raussendorf--Harrington--Goyal (RHG) lattice~\cite{raussendorf2006}. The qubits are entangled via optical CZ gates and decoded by minimum-weight matching~\cite{higgott2025} with the analog information of the GKP measurements~\cite{fukui2018}. The noise is assumed to be the finite quality of the GKP states, which we model as a Gaussian displacement of variance $\sigma^2$ in each quadrature. On the lattice of Eq.~\eqref{eq:rectangle_lattice_operator} this gives $\xi=2 - e^{-\pi\sigma^2/2} - e^{-2\pi\sigma^2}$~\cite{marek2024}, and we quote $\sigma^2$ as the symmetric effective squeezing $\sigma^2_{\rm dB} = -10\log_{10}(2\sigma^2)$. The best generator, at $\xi_{\rm dB}=8.09$~dB, has $\sigma^2_{\rm dB}=13.8$~dB. A CZ gate copies the displacement of each qubit onto its neighbours, so a measured node carries its own displacement and those of its four neighbours, with an outcome variance of $5\sigma^2$~\cite{fukui2018}.

We simulate this stack on periodic RHG lattices of linear size 3 to 22, with a decoder that uses the analog information of each outcome (App.~\ref{app:threshold}). We fit its logical error per qubit and step to
\begin{equation}\label{eq:logical_error}
    p_{\rm L}(d_{\rm c}) = C\sum_{a=x,p}\bqty{\frac{\epsilon(\sqrt5\,\sigma_a)}{\epsilon(\sqrt5\,\sigma_{\rm th})}}^{\beta(d_{\rm c}+1)/2-\gamma},
\end{equation}
where $\epsilon(\sigma)\simeq\operatorname{erfc}\!\bqty{\sqrt\pi/(2\sqrt2\,\sigma)}$ is the probability that a displacement drawn from $\mathcal{N}(0,\sigma^2)$ is decoded to the wrong GKP peak, $d_{\rm c}$ is the smallest code distance for which $p_{\rm L}$ meets the logical error budget, and $C$, $\beta$ and $\gamma$ are fitted, with $\sigma_{\rm th}$ the threshold of the simulation (Table~\ref{tab:resource_params}). The largest code distance we allow is 199, and keeps designs with impractical code distances out of the results. The threshold $\sigma_{\rm th}$ corresponds to a quality that falls inside the FT band of Ref.~\cite{marek2024}, at $\xi_{\rm th} = 5.18$~dB, or 10.6~dB of effective squeezing. This is close to the 10.5~dB effective squeezing threshold of Ref.~\cite{bourassa2021}, which the same noise model maps to the optimistic edge of the band, 5.06~dB~\cite{marek2024}.

The cost is defined as the product of the number of optical components and the time they run. A surface-code patch of distance $d_{\rm c}$ has $d_{\rm c}^2$ sites per cluster layer, and a logical step takes $d_{\rm c}$ layers, so the computation consumes $Q_{\rm L}C_{\rm L}\,d_{\rm c}^3$ GKP states. A generator running at a clock rate $f_{\rm clock}$ delivers $p_{\vb n}\,f_{\rm clock}$ states per second on average, and it is built from $c_m = 2m + 1 + m(m+1)/2$ squeezers, detectors and beamsplitters. This gives the component-time
\begin{equation}\label{eq:generator_time}
    K = N_{\rm comp}\,T_{\rm run} = \frac{c_m\,Q_{\rm L}\,C_{\rm L}\,d_{\rm c}^{\,3}}{p_{\vb n}\,f_{\rm clock}},
\end{equation}
which grows with the size of each generator. The component-time $K$ does not depend on how the generators are multiplexed. For the rate $f_{\rm clock}$ we take the repetition rate at which fast transition-edge sensors for GKP heralding have been characterized~\cite{hummatov2023}. The rates only set the absolute numbers, and they do not change the ranking of the designs.

Equation~\eqref{eq:generator_time} contains the explicit tradeoff. The resources scale as $c_m\,d_{\rm c}^{\,3}/p_{\vb n}$, and not with the quality alone. Moving along the front towards higher quality lowers $d_{\rm c}$ and lowers $p_{\vb n}$, and the best design is where the two effects balance.

Figure~\ref{fig:resource_estimation}(a) shows $K$ along the fronts of $m=2,3$ and 4, with and without a squeezing cap. Close to the threshold there is no design within the largest code distance we allow. Past that, each curve depends on which effect wins. With unbounded squeezing, $K$ falls with the quality as long as the code distance shrinks faster than the yield drops. For $m=3$ that holds almost up to its maximum quality, while for $m=4$ it stops well before the high-quality end, where the heralding probability collapses. With a cap, every curve has a minimum distinct from its quality maximum.

Table~\ref{tab:resource_designs} compares the resource optimum with the design with the highest quality. For $m=4$ the optimum is (24,12,3,3), at 7.45~dB without a cap, and (16,6,2,2) at 6.56~dB under both caps. We do not limit the number of photons that one detector resolves, and the cheapest designs count up to 38 photons on one detector. With at most 20 photons per detector, the cheapest design costs about four times more without a cap (App.~\ref{app:methods}). The maximum-quality generator needs a smaller code distance, but its heralding probability is orders of magnitude lower, and its component-time is $500$ to $3\times10^4$ times larger than that of the $m=4$ optimum. This gap widens as the cap tightens, because the cap penalizes the circuits of higher stellar rank $N$ the most. For $m=2$ and $m=3$, the optimum moves to fewer photons and lower quality as the cap tightens.

Without a cap, the generator with the lowest $K$ in our sweep has $m=2$, the pattern (38,16) at 6.23~dB, and it costs about a third of the $m=3$ optimum, even though that one has a higher quality. Under a 15~dB cap the optimum still has $m=2$, with the pattern (30,14) at 6.01~dB, and it costs about half as much as the optima of $m=3$ and $m=4$. Under a 12~dB cap the generator with more modes becomes the cheapest, about 40\% below $m=2$, because it needs fewer photons for the same quality (Fig.~\ref{fig:joint_pareto_front}), which the cap penalizes less.

Figure~\ref{fig:resource_estimation}(b) reads the tradeoff of Eq.~\eqref{eq:generator_time} for the resource optimum and the maximum-quality design. Each design is a line of constant $K$, bounded on one side by the shortest runtime that the cluster clock allows, and on the other by the smallest machine, with one generator per site. Solid lines assume that the heralded states are ideally buffered and routed at the average rate. Filling every site at every clock tick on demand, without the buffer, requires more generators than the average. For a failure probability $\delta$ per site and tick, the factor is $\ln(1/\delta)\approx6.9$. The blueprint of Ref.~\cite{bourassa2021} replaces a missing GKP state by a squeezed state, and tolerates such replacements up to a finite rate, for instance $p_{\rm swap} = 0.1$ at about 13.3~dB of effective squeezing. Our $\delta = 10^{-3}$ is a conservative choice.

This estimate is optimistic, because it assumes ideal generators (Sec.~\ref{sec:discussion}) and lossless switching and buffering, and it leaves out magic-state factories~\cite{beverland2022}, the routing of the multiplexing network, and the latency of the decoder~\cite{higgott2025}. The absolute numbers are therefore lower bounds.

The resources are set by the heralding probability. At 15~dB, the cheapest design needs $1/p_{\vb n}\simeq2\times10^4$ attempts for each delivered state, while each logical qubit uses $d_{\rm c}^{\,3}\simeq6\times10^4$ states per step (Table~\ref{tab:resource_designs}). Choosing the maximum-quality design of $m=4$ instead divides $d_{\rm c}^{\,3}$ by about 45, but multiplies $1/p_{\vb n}$ by about $6\times10^4$.

The success probability is low because every detector has to see its own count for a specific joint measurement pattern. A control mode is a Gaussian mode whose photon number fluctuates on the scale of its mean~\cite{dodonov1994}, and the optimal radials set this mean to the heralded count (Lemma~\ref{lem:radial}). A single detector therefore heralds with probability $c/n_j$, with $c\simeq0.24$ for our circuits~\cite{fiurasek2025}. 
If the detectors were independent, $p_{\vb n}\simeq\prod_jc/n_j$, which falls exponentially with the number of detectors. Correlations between the control modes can raise $p_{\vb n}$ above this product. Below saturation, when the target is fixed and the quality leaves part of the shape free, the circuits spend it on the yield and gain up to a factor of two per detector. When the quality fixes the shape, the success probability for the circuit falls back close to the product law (Fig.~\ref{fig:probability_scaling}). Along the front of each $m$, $p_{\vb n}$ therefore falls roughly as $N^{-m}$.

\section{Discussion}\label{sec:discussion}

We have studied which states a heralded Gaussian generator can prepare exactly, and at what cost. The circuit parameters act on the output through its shape, and the number of shape parameters bounds the states that can be produced. Only patterns that spread the photons across the control modes attain this bound. Below this saturation line, the generator produces the floor state, and the free shape parameters raise the heralding probability. Above it, quality and probability trade off, and two control modes are already enough to enter the fault-tolerance band. As circuits, the optimal points need calibrated meshes and more squeezing than the state of the art. The designs that minimize the cost of a large-scale quantum computer balance the quality with the success probability, at 6 to 7.5~dB, rather than maximizing the quality.

The resource estimate shows that heralded generation is limited by its success probability. Better quality needs more photons, and reaching the floor with more photons requires more detectors. Each new detector divides $p_{\vb n}$ by about $n_j/c$, and with a squeezing cap $p_{\vb n}$ also falls exponentially with $N$. This limit comes from heralding on a single pattern. Delivering one state per site and clock tick takes about $1/p_{\vb n}$ generators per site on average, from $2\times10^4$ to $2\times10^5$ for the cheapest designs under a 15~dB cap, and $\ln(1/\delta)$ times more to fill every site quasi-deterministically~\cite{takase2024}.

Several approaches around this limit are being explored. For instance, a generator can be optimized to accept many valid measurement outcomes, and then correct each output with an adaptive Gaussian operation~\cite{takase2024, ismailzadeh2026}. This raises the overall success probability, but the delivered quality is never better than that of the best accepted pattern (Prop.~\ref{prop:single_pattern}). Alternatively, smaller non-Gaussian states, such as cat states, can be bred into GKP states through beamsplitters and homodyne detection~\cite{vasconcelos2010, weigand2018, konno2024, erkilic2026}, and adaptive corrections make every homodyne outcome usable~\cite{weigand2018}. The component-time metric of Eq.~\eqref{eq:generator_time} compares these schemes on the same footing, which we leave for a follow-up work.

Our study assumes an idealized generator, with lossless propagation, PNR detectors with unit efficiency and no dark counts, and Gaussian inputs and linear optics without errors. Under these assumptions the heralded output is a pure core state with a sharp stellar rank $N$, and every result above is stated for that object. Real generators differ from this in two distinct ways, and they act very differently on our results.

Calibration defects keep the output inside the model, leaving the structural results untouched. The saturation bound is a dimension count, so a miscalibrated Gaussian circuit still maps into the same image variety with the same dimension. The design rules are combinatorial, and therefore still apply. The rank certificates still hold because full rank is an open condition that is stable in a neighbourhood of the ideal point. What degrades is the achieved quality, and since the floor $\xi_{\min}(N)$ is a best possible bound, a defect can only move a state away from it. Below saturation, the floor is then attained up to calibration precision. The sensitivity analysis of Sec.~\ref{sec:sensitivity} quantifies the size of this drop.

Loss and non-ideal detection are different, because they leave the model class. Loss makes the output mixed and blurs the sharp stellar rank the reachability theorem is built on~\cite{chabaud2020}, and the quality drops at first order in the loss, as opposed to the second order drop of the floor circuits under calibration errors. The generator is most sensitive to photon loss before the detectors, since a detector that misses photons, counts dark ones, or saturates heralds the wrong pattern, and the output becomes a mixture of the states of several patterns. A detector loss of 0.12 to 0.47\% already brings the designs of Table~\ref{tab:resource_designs} to the FT threshold, and the designs with more modes tolerate more (App.~\ref{app:loss}). Impure squeezed inputs also make the output mixed. 
We leave the re-derivation of the theory under these channels as an open problem. For loss, we place our results next to the semidefinite-programming (SDP) bound of Ref.~\cite{motamedi2026}. Our floor bounds the quality of a lossless generator at a fixed stellar rank, and their bound holds under loss for any number of detected photons.

The rank analysis and the quality--yield optimization apply to other non-Gaussian states as well, including multimode ones, since an $(n_{\rm s} + m)$-mode Gaussian state heralds a core polynomial in its $n_{\rm s}$ signal variables. A suitable witness of non-Gaussianity can be defined following Ref.~\cite{provaznik2026} to quantify the closeness to the target state. Above saturation, displaced inputs could raise the quality with their extra parameters, which we leave open. Other open problems include extending the equality of the rank law of Prop.~\ref{prop:ranklaw} beyond the range we compute, for generators with and without displaced inputs.

\textit{Note added.} While completing this manuscript, we became aware of the work of Kuchař and Fiurášek~\cite{kuchar2026}, who independently proved Lemma~\ref{lem:radial} for sources with displacements, and extended the analysis to squeezing bounds and imperfect detection.

\begin{acknowledgements}
    This work was supported by the European Commission (QUADRATURE: 101099697), the MICIU and European ERDF (PID2024-158682OB-C31, PID2023-147059OB-I00, QCOMM-CAT), Generalitat Valenciana (CIPROM/2022/66), NextGenerationEU (PRTR-C17.I1), the Generalitat de Catalunya through the ICREA Academia Award 2024, and the FI-STEP predoctoral programme of the Department of Research and Universities of the Generalitat de Catalunya, co-funded by the European Social Fund Plus (2025 STEP 00171). The authors used Anthropic's Claude Opus 4.6 and 5.5 to optimize and organize the code of the simulations from the author's original scripts, to write the code of the figures and tables, and to help simplify the proofs and check them numerically. The authors directed this use, checked its outputs, and take full responsibility for the content of this article.
\end{acknowledgements}

\section*{Data availability}
The code and data that support the findings of this article are available from the authors upon reasonable request, and will be released in a public repository.

\appendix
\section{Proofs}\label{app:proofs}

\subsection{Proof of Theorem~\ref{thm:saturation}}

The upper bound is a count of dimensions (Sec.~\ref{sec:saturation}). For the lower bound it is enough to find, for every $N$, one pattern and one shape at which $J_{\vb n}$ has rank $\min(T,d)$, since the rank at any shape bounds the generic rank from below. For $N\le1$, $T=0$ and there is nothing to prove. Without loss of generality, we take the gauge $a_j=1$, $B=\vb s$, and use the polynomials $\mathcal H_k(z;s)$ of Eq.~\eqref{eq:hermite}. We split the proof into five steps, and summarize each of them below:

The idea is to pick a shape where the rank of $J_{\vb n}$ can be computed by hand. At a diagonal shape the modes decouple, and every output is a product of Hermite polynomials (Step 1). A relation between the columns of $J_{\vb n}$ must then hold at every zero of $P_{\vb n}$, which gives a linear system for its coefficients (Step 2). The matrix in this system is block triangular, and the total rank is at least the sum of the rank of each of its diagonal blocks (Step 3). We then need to show its diagonal blocks have full rank (Step 4). Step 5 chooses the patterns $\vb n$.

\begin{proof}
    \emph{Step 1.} Let $s_{jl}=0$ for $j\neq l$ and $s_{jj}=\sigma_j<0$. The modes are uncoupled, every output factorizes as $P_{\vb\mu}\propto\prod_j\mathcal H_{\mu_j}(z;\sigma_j)$, and by Eq.~\eqref{eq:derivative_identity} the columns of $J_{\vb n}$ are, up to non-zero constants, the coefficient vectors of
    \begin{align}
        c_{jj} &= \mathcal H_{n_j-2}\prod_{i\neq j}\mathcal H_{n_i},\nonumber\\
        c_{jl} &= \mathcal H_{n_j-1}\, \mathcal H_{n_l-1}\prod_{i\neq j,l}\mathcal H_{n_i},
    \end{align}
    where each $\mathcal H_k$ carries the $\sigma$ of its own mode. For $\sigma<0$, $\mathcal H_n(z;\sigma)=|\sigma|^{n/2}\,\mathrm{He}_n(z/\sqrt{|\sigma|})$, with $\mathrm{He}_n$ the Hermite polynomial. The $\mathrm{He}_n$ are orthogonal polynomials for the weight $e^{-x^2/2}$, so their zeros are real and simple. The zeros of $\mathcal H_n$ are therefore real, simple and symmetric around $z=0$, with $z=0$ one of them only when $n$ is odd, and they all scale with $\sqrt{\abs{\sigma}}$.

    \emph{Step 2.} We take a pattern with $n_j\ge2$ and at most one odd $n_j$, and $\sigma_j$ such that the non-zero zeros of different modes differ. Up to the constants of Step 1, a relation between the columns of $J_{\vb n}$ reads $\sum_j\alpha_jc_{jj} + \sum_{j<l}\beta_{jl}c_{jl}=0$. It is an identity between polynomials, so it holds at every $z$. At a zero $\zeta\neq0$ of $\mathcal H_{n_j}$, every term containing $\mathcal H_{n_j}$ vanishes, and only $\alpha_j$ and the $\beta_{jl}$ of mode $j$ remain, with $\beta_{jl} = \beta_{lj}$ for $l<j$. We divide what remains by $\zeta\mathcal H_{n_j-1}(\zeta)\prod_{l\neq j}\mathcal H_{n_l}(\zeta)$, which does not vanish, since the other modes have no zero at $\zeta$, and $\mathcal H_{n_j-1}(\zeta) = \mathcal H'_{n_j}(\zeta)/n_j\neq0$ at a simple zero. With Eq.~\eqref{eq:hermite} at $\zeta$, $(n_j-1)\sigma_j\mathcal H_{n_j-2}(\zeta)=-\zeta\mathcal H_{n_j-1}(\zeta)$, the relation becomes
    \begin{equation}\label{eq:app_relation}
        \gamma_j\alpha_j + \sum_{l\neq j}\rho_l(\zeta)\beta_{jl} = 0,
    \end{equation}
    with
    \begin{equation}\label{eq:app_relation_coeffs}
        \gamma_j = -\frac{1}{(n_j - 1)\sigma_j}\qc \rho_l(\zeta) = \frac{\mathcal H_{n_l-1}(\zeta)}{\zeta\mathcal H_{n_l}(\zeta)}.
    \end{equation}
    Mode $j$ gives one equation for each of its $k_j = \floor{n_j/2}$ positive zeros $\zeta_{j,1}<\cdots<\zeta_{j,k_j}$, and the negative zeros give the same equations, since $\rho_l$ is even. With at most one odd $n_j$, there are $\sum_jk_j = \floor{N/2} = T$ equations. We write them in a $T\times d$ matrix $M$, with one row per positive zero and one column per $s_{jl}$. Every relation between the columns of $J_{\vb n}$ solves $M(\alpha,\beta)=0$, and therefore $J_{\vb n}$ has at least as many independent columns as $M$.

    \emph{Step 3.} We order the rows of $M$ by mode, and assign every coupling $s_{jl}$ to the later of its two modes, so mode $j$ has $j$ coordinates: $s_{jj}, s_{1j}, \dots, s_{j-1,j}$. We order the columns in the same way. By Eq.~\eqref{eq:app_relation}, a row of mode $j$ only has non-zero entries in the columns of the couplings that involve mode $j$. Those in the column of mode $j$ form a diagonal block, and the couplings $s_{jl}$ with $l>j$ belong to later modes. No entry falls to the left, so $M$ is block upper triangular. For $m=3$ and $\vb n = (2,4,6)$,
    \begin{equation}\label{eq:app_example}
        M =
            \begin{pNiceArray}{c|cc|ccc}[first-row,first-col,margin]
            & s_{11} & s_{22} & s_{12} & s_{33} & s_{13} & s_{23}\\
            \zeta_{1,1} & \gamma_1 & 0 & \rho_2 & 0 & \rho_3 & 0\\ \hline
            \zeta_{2,1} & 0 & \gamma_2 & \rho_1 & 0 & 0 & \rho_3\\
            \zeta_{2,2} & 0 & \gamma_2 & \rho_1 & 0 & 0 & \rho_3\\ \hline
            \zeta_{3,1} & 0 & 0 & 0 & \gamma_3 & \rho_1 & \rho_2\\
            \zeta_{3,2} & 0 & 0 & 0 & \gamma_3 & \rho_1 & \rho_2\\
            \zeta_{3,3} & 0 & 0 & 0 & \gamma_3 & \rho_1 & \rho_2
        \end{pNiceArray},
    \end{equation}
    where each $\rho_l$ stands for its value at the zero of its row. In general, the diagonal block of mode $j$ is the $k_j\times j$ matrix
    \begin{equation}\label{eq:app_block}
        D_j=\pmqty{\gamma_j & \rho_1(\zeta_{j,1}) & \cdots & \rho_{j-1}(\zeta_{j,1})\\
        \vdots & \vdots & & \vdots\\
        \gamma_j & \rho_1(\zeta_{j,k_j}) & \cdots & \rho_{j-1}(\zeta_{j,k_j})}.
    \end{equation}
    The rank of a block-triangular matrix is at least the sum of the ranks of its diagonal blocks.
    \begin{equation}\label{eq:app_rank_sum}
        \operatorname{rank}J_{\vb n}\ge\operatorname{rank}M\ge\sum_{j=1}^m\operatorname{rank}D_j.
    \end{equation}

    \emph{Step 4.} The block $D_j$ has rank at most $\min(k_j,j)$, its number of rows or of columns. To show that it reaches this value for almost every $\sigma$, it is enough to find one non-zero minor of that size. Let $\Delta_p$ be the minor of the first $p$ rows and columns of $D_j$, with rows $\zeta_{j,1},\dots,\zeta_{j,p}$ and columns $\gamma_j,\rho_1,\dots,\rho_{p-1}$. We prove by induction on $p$ that $\Delta_p\neq0$ for almost every $\sigma$, up to $p=\min(k_j,j)$. We do that by using two properties of the columns: each column has its own parameter, since the function $\rho_l$ depends on $\sigma_l$ alone; and $\rho_l(\zeta)$ has $\mathcal H_{n_l}(\zeta;\sigma_l)$ in its denominator, so it diverges when $\zeta$ approaches a zero of mode $l$, where its numerator does not vanish (Step 2). For instance, for $n_1=2$, $\rho_1(\zeta)=1/(\zeta^2-\abs{\sigma_1})$.
    \begin{enumerate}
        \item For $p=1$, $\Delta_1=\gamma_j$, which is non-zero for every $\sigma_j$.
        \item Now suppose that $\Delta_{p-1}\neq0$ for almost every $\sigma$. Going from $\Delta_{p-1}\to\Delta_p$ adds the row $\zeta_{j,p}$ and the column $\rho_{p-1}$. Expanding $\Delta_p$ along this column gives one term per row,
        \begin{equation}\label{eq:app_minor_expansion}
            \Delta_p = \rho_{p-1}(\zeta_{j,p})\Delta_{p-1} + \sum_{i<p}\rho_{p-1}(\zeta_{j,i})C_i,
        \end{equation}
        where the $C_i$ are the signed cofactors. Both $\Delta_{p-1}$ and the $C_i$ only contain the first $p-1$ columns, so they do not depend on $\sigma_{p-1}$. We fix $\sigma_1,\dots,\sigma_{p-2}$, and $\sigma_j$ at values where $\Delta_{p-1}\neq0$, and choose $\sigma_{p-1}$ so that the smallest positive zero of mode $p-1$ approaches $\zeta_{j,p}$. The other, larger, zeros of mode $p-1$ scale with it and lie beyond $\zeta_{j,p}$, so none of them is close to $\zeta_{j,1},\dots,\zeta_{j,p-1}$. As the smallest zero approaches $\zeta_{j,p}$, $\rho_{p-1}(\zeta_{j,p})$ diverges, while $\rho_{p-1}(\zeta_{j,i})$ stays finite for $i<p$. The first term of Eq.~\eqref{eq:app_minor_expansion} then dominates, and $\Delta_p\neq0$. Since $\Delta_p$ is a ratio of polynomials in $\sigma$, being non-zero at one point makes it non-zero for almost every $\sigma$, as we saw for the minors of $J_{\vb n}$ in Sec.~\ref{sec:certificate}.
    \end{enumerate}
    At $p=\min(k_j,j)$, $\Delta_p$ is a non-zero minor of that size, so $D_j$ has rank $\min(k_j,j)$ for almost every $\sigma$. Each block, like the condition that the zeros of different modes differ, only fails on a set of lower dimension, so one choice of $\sigma$ makes every block full rank at once. 

    \emph{Step 5.} At or below saturation $N\le m(m+1)+1$. Let $r\le m$ be the smallest number of modes with $N\le r(r+1)+1$, and take $\vb n = \pqty{2,4,\dots,2r-2,N-r(r-1)}$ on the first $r$ modes and no photons on the other $m-r$. A mode without photons has vanishing columns (Lemma~\ref{lem:activation}), so the rank is that of the first $r$ modes. Then $n_r\ge2$ by the choice of $r$, $k_j=j$ for $j<r$ and $k_r\le r$. By Step 4, every block has full row rank, and by Eq.~\eqref{eq:app_rank_sum} the rank reaches $\sum_jk_j=T$, the number of rows. For $m=3$ and $N=12$ this is the pattern $(2,4,6)$ of Eq.~\eqref{eq:app_example}. Above saturation, take $\vb n = \pqty{2,4,\dots,2m-2,N-m(m-1)}$. Then $k_j=j$ for $j<m$ and $k_m\ge m$, so every block has full column rank, and the rank reaches $\sum_jj = d$, the number of columns. In both patterns only the last entry can be odd, as Step 2 requires. Together with the upper bound, this proves Eq.~\eqref{eq:maximum_rank}.
\end{proof}

\subsection{Proof of Lemma~\ref{lem:radial}}

\begin{proof}
    Fix the shape, and take as reference ($\vb u = 0$) any physical circuit with that shape. Rescaling the couplings as $a_j\to e^{u_j}a_j$ and $B_{jl}\to e^{u_j+u_l}B_{jl}$ keeps every $s_{jl}$ untouched, and with it the state. In the Bargmann function of Eq.~\eqref{eq:gaussian_output} this is the substitution $w_j\to e^{u_j}w_j$, so the Fock amplitude with $q_j$ photons in control $j$ picks up the factor $e^{\vb u\cdot\vb q}$, with $\vb u\cdot\vb q = \sum_ju_jq_j$.

    For the heralded pattern this factor is common to every coefficient, $c_{\vb n, k}(\vb u) = e^{\vb u\cdot\vb n}\,c_{\vb n, k}(0)$, and Eq.~\eqref{eq:heralding_probability} splits into
    \begin{align}\label{eq:logP-split}
        \log p_{\vb n}(\vb u) &= 2\,\vb n\cdot\vb u + h(\vb u) + \log\norm{c(0)}^2_w,\nonumber\\
        h(\vb u) &= \log\abs{Z(\vb u)}^2.
    \end{align}
    The linear term favours strong couplings, which makes the heralded photons more likely. The normalization term $h$ works against it, and drops as the couplings approach the physical limit $\norm{A'(\vb u)}\to1$. Next is the curvature of $h$.

    The normalization follows from the same substitution. At $\vb u=0$ the Gaussian state is normalized, and the control pattern $\vb q$ fires with probability $p_{\vb q}$. After the substitution, the unnormalized Gaussian has total norm $1/\abs{Z(\vb u)}^2$, and the weight of every outcome is multiplied by $e^{2\vb u\cdot\vb q}$, so
    \begin{equation}\label{eq:cgf-def}
        \frac{1}{\abs{Z(\vb u)}^2}=\frac{1}{\abs{Z(0)}^2}\sum_{\vb q}p_{\vb q}\,e^{2\vb u\cdot\vb q}=\frac{1}{\abs{Z(0)}^2}\ev*{e^{2\vb u\cdot\hat{\vb n}}}.
    \end{equation}
    The sum converges exactly for the physical circuits of this shape, which therefore form a convex region in $\vb u$. Taking the logarithm, $h(\vb u)=h(0)-\Lambda(2\vb u)$, with $\Lambda(\vb y)=\log\ev*{e^{\vb y\cdot\hat{\vb n}}}$ the cumulant generating function of the control photon numbers, which for a Gaussian state follows in closed form from a Gaussian integral~\cite{dodonov1994}. Its derivatives are the moments of the photon counts,
    \begin{equation}
        \partial_{y_j}\Lambda = \ev*{\hat n_j}\qc 
        \partial_{y_j}\partial_{y_l}\Lambda = \operatorname{Cov}(\hat n_j, \hat n_l),
    \end{equation}
    taken over the distribution $p_{\vb q}e^{\vb y\cdot\vb q}$, which at $\vb y = 2\vb u$ is the photon statistics of the rescaled circuit. Thus, the curvature of $\log p_{\vb n}(\vb u)$ gives
    \begin{equation}\label{eq:hess}
        \nabla^2\log p_{\vb n}(\vb u)=\nabla^2 h(\vb u)=-4\,\operatorname{Cov}_{\vb u}(\hat{\vb n}).
    \end{equation}
    The minus sign makes $\log p_{\vb n}$ concave; stronger couplings raise the mean photon numbers, but the normalization penalizes, so the yield peaks instead of diverging.

    The covariance is positive definite, unless some combination of the photon numbers takes the same value on every outcome. With every control coupled to the signal $a_j\ne0$ (Sec.~\ref{sec:coefficients}), each control can fire alone, pairing its photon with a signal photon, which rules this out. Then $\log p_{\vb n}$ is strictly concave and its maximum is unique.
\end{proof}

\subsection{Single-pattern schemes}

\begin{proposition}[Single-pattern bound]\label{prop:single_pattern}
    Let a Gaussian state, pure or mixed, be measured by photon counting on all modes but one, let a set $\mathcal S$ of patterns be accepted, and let the output of each accepted pattern $\vb n$ be corrected by a Gaussian unitary $\hat U_{\vb n}$. The delivered state $\rho_{\mathcal S}$ then satisfies $\xi(\rho_{\mathcal S})\ge\min_{\vb n\in\mathcal S}\xi(\rho_{\vb n})$.
\end{proposition}
\begin{proof}
    The quality of Eq.~\eqref{eq:quality_metric} is a minimum of functions that are linear in $\rho$, so it is concave, $\xi(\sum_kw_k\rho_k)\ge\sum_kw_k\,\xi(\rho_k)$. The minimum runs over all Gaussian unitaries, and composing Gaussian unitaries $\hat V\hat U$ gives another Gaussian unitary, so $\xi(\hat U\rho\,\hat U^\dagger)=\xi(\rho)$. The delivered state is
    \[
        \rho_{\mathcal S} = \sum_{\vb n\in\mathcal S}\frac{p_{\vb n}}{P_{\mathcal S}}\,\hat U_{\vb n}\rho_{\vb n}\hat U_{\vb n}^\dagger,
    \]
    with $P_{\mathcal S}=\sum_{\vb n\in\mathcal S}p_{\vb n}$, so 
    \[
        \xi(\rho_{\mathcal S})\ge\sum_{\vb n\in\mathcal S}\frac{p_{\vb n}}{P_{\mathcal S}}\,\xi(\rho_{\vb n})\ge\min_{\vb n\in\mathcal S}\xi(\rho_{\vb n}).
    \]
\end{proof}
\noindent The bound holds for the quality only. Accepting more patterns raises the rate to $P_{\mathcal S}$.

\section{Rank of the patterns}\label{app:certificates}

The rank of the Jacobian of Sec.~\ref{sec:certificate} decides which patterns can reach the target, and therefore which ones we optimize. In floating point precision, its singular values spread over many orders of magnitude, and the rank depends on where the line is drawn between small and zero. We avoid this by evaluating the Jacobian at a random shape with integer entries, where its rank can be computed in exact arithmetic. A random shape gives the generic (largest) rank of the pattern, and any other shape can only give less.

\begin{table}[tbp]
    \begin{ruledtabular}
    \begin{tabular}{ccrrrrrr}
    & & & \multicolumn{2}{c}{Full rank} & \multicolumn{3}{c}{Rank limited by} \\
    \cline{4-5}\cline{6-8}
    $m$ & $N$ & Patterns & Rules & Other & $n_j=1$ & Detector & Group \\
    \hline
    1 & 2--3 & 2 & 2 & 0 & 0 & 0 & 0 \\
    2 & 2--7 & 12 & 6 & 4 & 2 & 0 & 0 \\
    3 & 3--13 & 67 & 29 & 19 & 7 & 12 & 0 \\
    4 & 4--21 & 431 & 180 & 118 & 37 & 72 & 24 \\
    5 & 5--31 & 3{,}029 & 1{,}258 & 900 & 343 & 392 & 136 \\
    \hline
    sum & & 3{,}541 & 1{,}475 & 1{,}041 & 389 & 476 & 160 \\
    \end{tabular}
    \end{ruledtabular}
    \caption{Patterns with $m\le5$ control modes at or below saturation, sorted by their rank. Full-rank patterns reach $T=\floor{N/2}$. Rules counts those that follow the three design rules, and Other the remaining full-rank patterns, all of them below saturation and with at least one single-photon mode. The rest are limited by their single-photon modes, by one detector that holds too many photons, or by a group of detectors that together hold too many. A pattern limited in two ways is counted once, in the first column that applies.}
    \label{tab:patterns}
\end{table}

Table~\ref{tab:patterns} sorts every pattern with $m\le5$ at or below saturation by its rank. All 1{,}475 patterns that follow the design rules are full rank, and the solutions of Sec.~\ref{sec:floor} reach the floor state for each of them. The other full-rank patterns lie below saturation, where single-photon modes leave coordinates to spare.

The last case extends Lemma~\ref{lem:concentration} to a group of detectors that holds most of the photons. This limits the rank like a heavy detector, since the photons outside this group can only open a few directions. For example, $(9,9,1,1)$ has rank 7, one less than Eq.~\eqref{eq:rank_law}. With at least two photons in every mode this effect first appears at $m=6$, with $(21,11,2,2,2,2)$, and it does not affect the designs we use and report. A proof would follow the one from Lemma~\ref{lem:concentration}, counting the directions that the photons outside the group can add, at most two per photon for a pair of detectors.

\section{Methods}\label{app:methods}

\subsection{Optimization details}

\paragraph{Below saturation.} We maximize the heralding probability on the fiber of the floor state (Sec.~\ref{sec:fiber}). Inverting $\Phi_{\vb n}$ onto $\vb v^\star$ from a random shape gives a first circuit on the fiber. Any shape on it already produces the floor state, so we vary the free variables along the fiber towards a higher yield, solving the inner problem with Lemma~\ref{lem:radial} at every step. We repeat this from many random shapes and keep the best circuit.

\paragraph{Above saturation.} We minimize the quality over the shapes of the patterns allowed by the design rules, with the lattice of Eq.~\eqref{eq:quality_metric} optimized for every state. Each search starts from random shapes and from the best circuits at nearby $N$, i.e., $N\pm1$ and $N\pm2$. We sweep the points of each $m$ up and down in $N$, and stop when a sweep improves none of them.

\paragraph{Joint front.} Every pattern allowed by the design rules has its own curve. We maximize $\log p_{\vb n}$ under a quality budget and lower the budget step by step from the best quality of the pattern, with the shape and the lattice optimized together at every step. We use a budget and not a weighted sum of $\log p_{\vb n}$ and $\xi$, because a weighted sum only finds the points on the convex part of the front, and most points of the front of Fig.~\ref{fig:joint_pareto_front} are not on it.

\paragraph{Squeezing cap.} We impose the cap on the largest singular value of $A$, and maximize $\log p_{\vb n}$ over the radials and $a_{00}$. The least peak squeezing of a circuit is the minimum of this largest singular value over $a_{00}$.

\begin{table}[tbp]
    \begin{ruledtabular}
    \begin{tabular}{cccccc}
    \multicolumn{6}{l}{(a) Fiber search, below saturation} \\
    $m$ & $N$ & Points & \multicolumn{2}{c}{Starts per point} & Found twice \\
    \hline
    2 & 4--5 & 2 & \multicolumn{2}{c}{462} & 2 \\
    3 & 6--11 & 6 & \multicolumn{2}{c}{450--3{,}202} & 6 \\
    4 & 8--19 & 12 & \multicolumn{2}{c}{450--3{,}181} & 11 \\
    5 & 10--28 & 18 & \multicolumn{2}{c}{209--5{,}934} & 12 \\
    \hline\hline
    \multicolumn{6}{l}{(b) Quality search} \\
    $m$ & $N$ & Patterns & Searches & Points raised & Largest gain (dB) \\
    \hline
    1 & 2--54 & 53 & 5{,}294 & 0 & 0 \\
    2 & 4--54 & 676 & 25{,}065 & 0 & 0 \\
    3 & 6--54 & 3{,}746 & 274{,}194 & 24 & 0.22 \\
    4 & 8--54 & 10{,}220 & 452{,}255 & 11 & 0.08 \\
    \end{tabular}
    \end{ruledtabular}
    \caption{Convergence of the searches. (a) Random starts of the fiber search at the best pattern of each $(m,N)$, and the number of points whose best heralding probability was found by at least two starts. (b) Patterns and local searches of the quality search, the number of points $(m,N)$ whose best quality rose by more than 0.005~dB after the first sweep, and the largest such gain.}
    \label{tab:convergence}
\end{table}

\paragraph{Convergence.} Below saturation, at least two independent starts reach the best yield at almost every point, and the exceptions, mostly $m=5$ at large $N$, are the lower bounds we report (Table~\ref{tab:convergence}). Above saturation, rerunning the sweep raised 24 points of $m=3$ by at most 0.22~dB, and 11 points of $m=4$ by at most 0.08~dB, which gives the designs of Table~\ref{tab:resource_designs}.

\subsection{Range and the generator limit}

\begin{figure*}[tbp]
    \centering
    \includegraphics[width=\linewidth]{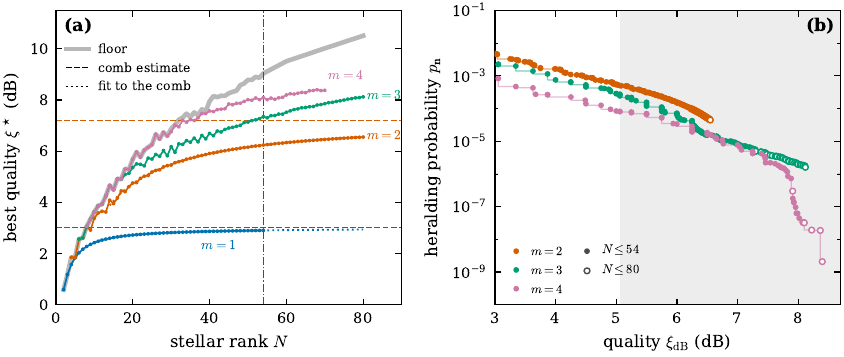}
    \caption{(a) Best quality against $N$ for $m=1$ to 4, with the floor (thick gray line), the comb estimates of $m=1$ and 2 (dashed) and the fits $\xi(N)=\xi_\infty+c/N^\alpha$ with $\xi_\infty$ at the comb value (dotted). The dash-dotted line marks $N=54$, the end of the main sweep. (b) Best heralding probability against the quality for $m=2$ to 4, up to $N=54$ (filled) and up to $N=80$ (open), with the fault-tolerance band shaded.}
    \label{fig:app_range}
\end{figure*}

\paragraph{Range.} Continued to $N=80$, the best quality of $m=2$ and $m=3$ keeps rising, and every $m$ holds the joint front up to the end of its sweep, so the takeovers of Fig.~\ref{fig:joint_pareto_front}(b) move with it (Fig.~\ref{fig:app_range}). For $m=4$ one search at $N=70$ took 1.4 core-hours, so we keep it at $N\le54$.

\begin{table}[tbp]
    \begin{ruledtabular}
    \begin{tabular}{ccccccc}
    & \multicolumn{2}{c}{Limit (dB)} & & \multicolumn{3}{c}{Largest $N$ searched} \\
    \cline{2-3}\cline{5-7}
    $m$ & Comb & Free fit & $\alpha$ & $N$ & Best (dB) & Floor (dB) \\
    \hline
    1 & 3.01 & 3.00 & 1.04 & 54 & 2.90 & 9.03 \\
    2 & 7.19 & 7.29 & 1.14 & 80 & 6.55 & 10.51 \\
    3 & 12.20 & --- & --- & 80 & 8.12 & 10.51 \\
    4 & 17.69 & --- & --- & 70 & 8.40 & 10.01 \\
    \end{tabular}
    \end{ruledtabular}
    \caption{How far the best quality rises with $N$. Comb is the estimate $1-\cos[\pi/(2^m+1)]$, and $\alpha$ the exponent of the fit $\xi(N)=\xi_\infty+c/N^\alpha$ with $\xi_\infty$ at the comb. Free fit is the limit of the same fit when $\xi_\infty$ is fitted too. For $m=3$ and 4 the comb lies above the floor, and we fit neither. The last columns give the largest $N$ of our search, the best quality we find there, and the floor at that $N$ (Fig.~\ref{fig:app_range}).}
    \label{tab:comb}
\end{table}

\paragraph{How far the quality rises.} In the large photon-number limit, the core polynomial of $m$ control modes is dominated by the saddle points of its generating function, i.e., the solutions of the $m$ quadratic equations $w_j[(\vb s\vb w)_j+z]=n_j$, of which there are at most $2^m$. Each saddle point gives one oscillating term, and the outcome becomes a comb of at most $2^m$ peaks times a Gaussian envelope. For such a comb, the stabilizer that shifts it by one peak has an expectation value of at most $\cos(\tfrac{\pi}{2^m+1})$, while the other stabilizer cannot exceed one, which bounds the quality by $\xi\ge1-\cos(\tfrac{\pi}{2^m+1})$. This is a leading-order estimate, but a fit $\xi(N)=\xi_{\infty}+c/N^\alpha$ to our best qualities follows it for $m=1$ and $m=2$ (Fig.~\ref{fig:app_range}(a), Table~\ref{tab:comb}), showing that the generators with one or two control modes have little left to gain. For $m=3$ and 4, the comb limit lies above the floor, so the floor is the tighter limit.

\subsection{Detector resolution} 

Limiting each detector to 20 photons makes (19,19,6) the cheapest design without a cap, at 4.3 times the cost of (38,16). Under a 15~dB cap, (16,6,2,2) becomes the cheapest design, at 2.0 times the cost of (30,14). Under 12~dB, (16,6,2,2) is already the cheapest design.

\section{Sensitivity Analysis}\label{app:sensitivity}

\begin{figure}[tbp]
    \centering
    \includegraphics[width=\linewidth]{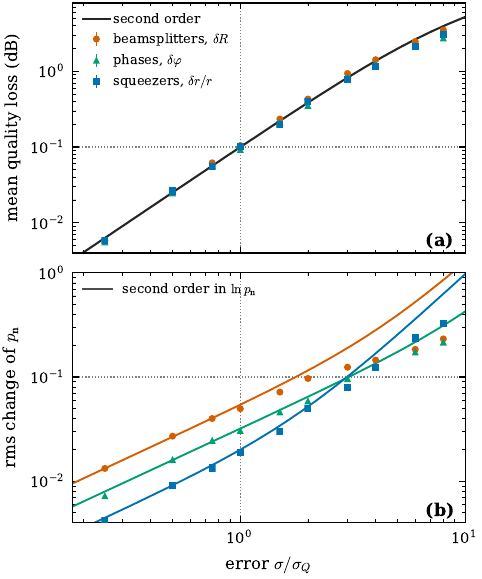}
    \caption{Monte Carlo check of the allowed errors on the floor circuit $\vb n=(9,5,2,2)$. Every beamsplitter angle ($\delta R$), internal phase of the mesh ($\delta\varphi$) or squeezer ($\delta r/r$) gets an independent error of standard deviation $\sigma$, in units of the allowed error $\sigma_Q$ of its group, with 300 circuits per point. (a) Mean quality loss, with the prediction at second order (line). (b) Root mean square change of $p_{\vb n}$, with the prediction at second order in $\log p_{\vb n}$ for each group (lines). Dotted lines mark $\sigma=\sigma_Q$, 0.1~dB and 10\%.}
    \label{fig:app_montecarlo}
\end{figure}

The circuit has $m{+}1$ squeezers $r_i$, followed by a rectangular mesh~\cite{clements2016}. Each element of the mesh is a beamsplitter of reflectivity $R=\cos^2\theta_k$ with a phase shifter $\varphi_k$ on one of its inputs, and a phase shifter on each output closes the mesh. These output phases have no effect, since a phase on the signal is a rotation of the output, which the quality absorbs, and a phase on a control mode does not change any photon-number probability~\cite{fiurasek2025,hanamura2026}. The internal phases act like the beamsplitter angles, with similar allowed errors (Fig.~\ref{fig:app_montecarlo}), so we only quote the angles and the squeezings.

Writing $\vb g_i$ for the columns of the mesh, the circuit matrix is $A=\sum_i\tanh r_i\,\vb g_i\vb g_i^T$, and an error in a squeezer or a beamsplitter moves it as
\begin{align}\label{eq:defect_channels}
    \pdv{A}{r_i} &= \pqty{1-\tanh^2r_i}\,\vb g_i\vb g_i^T, \nonumber\\
    \pdv{A}{\theta_k} &= G_k\,A + A\,G_k^T,
\end{align}
where $G_k$ is the generator of beamsplitter $k$, the antisymmetric matrix that rotates its two modes into each other, carried to the output through the part of the mesh after it. The response of the quality and of the heralding probability follows by the chain rule,
\begin{equation}\label{eq:sensitivity_chain}
    \pdv{\,(\xi,\log p_{\vb n})}{\lambda} = \pdv{\,(\xi,\log p_{\vb n})}{A}\cdot\pdv{A}{\lambda},
\end{equation}
for any parameter $\lambda$. The condition number $\kappa$ of a group of parameters, in Fig.~\ref{fig:sensitivity_analysis}(b), is
\begin{equation}\label{eq:condition_number}
    \kappa = \pqty{\sum_i\norm{\partial_{\lambda_i}\psi}^2}^{1/2},
\end{equation}
summed over the parameters of the group, with $\psi$ the normalized output state up to its global phase and a rotation, and $\lambda_i$ the beamsplitter angles or the relative errors $\delta r_i/r_i$ of the squeezers. Independent errors of standard deviation $\sigma$ on every parameter of the group change the state by $\sigma\kappa$ in root mean square.

\begin{table}[tbp]
    \begin{ruledtabular}
    \begin{tabular}{llcccc}
    & & \multicolumn{2}{c}{Beamsplitters (mrad)} & \multicolumn{2}{c}{Squeezers (dB)} \\
    \cline{3-4}\cline{5-6}
    Cap & $\vb n$ & Quality & $p_{\vb n}$ & Quality & $p_{\vb n}$ \\
    \hline
    no cap & (38,16) & \textbf{0.82} & 117 & \textbf{0.73} & 1.97 \\
     & (34,9,9) & \textbf{0.86} & 10 & \textbf{0.40} & 1.60 \\
     & (23,23,8) & \textbf{1.66} & 11 & \textbf{0.52} & 1.22 \\
     & (24,12,3,3) & \textbf{0.74} & 12 & \textbf{0.46} & 0.98 \\
     & (23,12,11,8) & \textbf{1.01} & 6 & 0.18 & \textbf{0.11} \\
    15 dB & (30,14) & \textbf{1.93} & 128 & 0.35 & \textbf{0.24} \\
     & (38,16) & \textbf{1.74} & 85 & 0.31 & \textbf{0.18} \\
     & (26,7,7) & \textbf{2.77} & 12 & \textbf{0.29} & 0.31 \\
     & (23,23,8) & \textbf{1.61} & 8 & \textbf{0.22} & 0.24 \\
     & (16,6,2,2) & \textbf{2.48} & 43 & \textbf{0.35} & 0.50 \\
     & (23,12,11,8) & \textbf{1.68} & 6 & 0.14 & \textbf{0.08} \\
    12 dB & (26,11) & \textbf{3.87} & 47 & 0.22 & \textbf{0.13} \\
     & (38,16) & \textbf{3.06} & 25 & 0.14 & \textbf{0.08} \\
     & (17,7,6) & \textbf{4.04} & 22 & 0.30 & \textbf{0.20} \\
     & (23,23,8) & \textbf{1.80} & 8 & 0.12 & \textbf{0.10} \\
     & (16,6,2,2) & \textbf{3.19} & 30 & \textbf{0.23} & 0.24 \\
     & (23,12,11,8) & \textbf{1.78} & 5 & 0.09 & \textbf{0.05} \\
    \end{tabular}
    \end{ruledtabular}
    \caption{Allowed calibration errors of the designs of Table~\ref{tab:resource_designs}, on their least peak squeezing circuits. Each entry is the standard deviation of independent errors on every beamsplitter angle, or on every squeezing, at which the quality drops by 0.1~dB on average (Quality) or the root mean square change of $p_{\vb n}$ reaches 10\% ($p_{\vb n}$). The smaller value of each pair, in bold, sets the precision.}
    \label{tab:tolerances}
\end{table}

The floor circuits and the designs sit at a minimum of the quality, so a small error lowers it only at second order. For independent errors of standard deviation $\sigma$ on a group, the mean change of the quality is $\ev{\delta\xi}=\tfrac12\sigma^2\sum_i\mathcal H_{ii}$, where $\mathcal H$ is the Hessian of the quality in the circuit parameters, with the lattice re-optimized for every circuit. For the squeezers the first order of $\log p_{\vb n}$ is small and the second order matters too, so we keep both. A Monte Carlo simulation on the floor circuit $\vb n=(9,5,2,2)$ confirms both expansions (Fig.~\ref{fig:app_montecarlo}).

We allow a mean quality drop of 0.1~dB, which gives
\begin{equation}\label{eq:tolerance_quality}
    \sigma_Q=\bqty{\frac{2\,(10^{0.01}-1)\,\xi}{\sum_i\mathcal H_{ii}}}^{1/2},
\end{equation}
and a root mean square change of $p_{\vb n}$ of 10\%. In Fig.~\ref{fig:sensitivity_analysis} the beamsplitter errors are quoted as $\delta R$, the change of reflectivity at a balanced beamsplitter, and the squeezer errors as relative errors $\delta r/r$. In Table~\ref{tab:tolerances} both are absolute, in mrad and in dB. A quality drop of 0.1~dB raises the component-time $K$ of the designs of Table~\ref{tab:resource_designs} by 14 to 72\% through the code distance, and a 10\% drop of $p_{\vb n}$ raises it by $\approx11\%$. The allowed errors grow as the square root of the quality drop and in proportion to the change of $\log p_{\vb n}$, so other choices follow from Table~\ref{tab:tolerances}.

The mesh of a circuit is not unique. At the least peak squeezing the two largest squeezings are equal, and a rotation between these two modes leaves $A$ unchanged while it changes the first beamsplitter acting on them. This changes the allowed beamsplitter error by up to a factor of two. We fix the rotation by a rule, which turns out to give the smallest allowed error or one close to it, so the numbers we report are conservative, and a better choice of this beamsplitter relaxes them.

Table~\ref{tab:tolerances} gives the allowed errors of the designs on their circuits of least peak squeezing. The quality sets the precision of the beamsplitters in every design, and their allowed error is larger under a cap, where the circuits use less squeezing. Under a cap the circuits sit on it, $p_{\vb n}$ changes at first order, and the heralding probability sets the precision of the squeezers in most designs.

\section{Loss}\label{app:loss}

We consider photon loss in two places, and we study its effect on the circuits of Table~\ref{tab:resource_designs}. For the first, we take uniform loss inside the mesh, and between the squeezers and the mesh, which commutes with the beamsplitters and moves to the outputs, right before the detectors. This loss is modelled as a beamsplitter of transmissivity $1-\epsilon$ in front of each detector, thus turning the output into a mixture of the heralded states of the patterns $\vb n + \vb d$. The quality therefore falls at first order in $\epsilon$, and higher orders matter for the designs with more photons. The second loss is the one on the signal mode, i.e., on the delivered state.

\begin{table}[tbp]
    \begin{ruledtabular}
    \begin{tabular}{lccccc}
    Design & Lossless & 0.1\% det. & 1\% det. & 1\% signal & $\epsilon$ at $\xi_{\rm th}$ \\
    \hline
    (38,16) & 6.23 & 5.40 & 2.25 & 4.95 & 0.13\% \\
    (30,14) & 6.01 & 5.35 & 2.47 & 4.98 & 0.13\% \\
    (26,11) & 5.81 & 5.27 & 2.71 & 4.95 & 0.12\% \\
    (34,9,9) & 7.19 & 6.49 & 3.52 & 6.38 & 0.37\% \\
    (23,23,8) & 7.35 & 6.76 & 3.68 & 6.50 & 0.46\% \\
    (26,7,7) & 6.66 & 6.15 & 3.66 & 6.03 & 0.35\% \\
    (17,7,6) & 6.16 & 5.93 & 4.30 & 5.59 & 0.47\% \\
    (24,12,3,3) & 7.45 & 6.79 & 3.79 & 6.70 & 0.46\% \\
    (23,12,11,8) & 8.09 & 7.16 & 3.62 & 7.08 & 0.45\% \\
    (16,6,2,2) & 6.56 & 6.21 & 4.16 & 6.04 & 0.47\% \\
    (22,10,10) & 6.69 & 6.46 & 4.71 & 5.88 & 0.73\% \\
    \end{tabular}
    \end{ruledtabular}
    \caption{Quality in dB of the designs of Table~\ref{tab:resource_designs}, and of (22,10,10), the cheapest design at 0.1\% detector loss, under loss before the detectors (det.) and on the delivered state (signal). The last column is the detector loss at which the quality falls to the threshold.}
    \label{tab:loss}
\end{table}

Table~\ref{tab:loss} gives the quality of each design. At 0.1\% detector loss the designs lose 0.2 to 0.9~dB, and at 1\% they fall to 2.3 to 4.3~dB, below the threshold. Table~\ref{tab:resource_designs} designs reach the threshold at a detector loss of about 0.13\% for $m=2$, 0.35 to 0.47\% for $m=3$, and 0.45 to 0.47\% for $m=4$. Every design loses about the same quality per detected photon, so the loss it tolerates grows with its margin above the threshold and falls with its number of photons, and the designs with more modes have more margin, fewer photons, or both. Loss on the delivered state acts after heralding, and 1\% of it costs 0.5 to 1.3~dB.

Loss also moves the resource optima. At 0.1\% detector loss no two-mode design keeps a useful margin above the threshold, and the cheapest generator becomes the three-mode design (22,10,10), at 6.46~dB under that loss and about 8 times the lossless cost.

\section{Threshold simulation}\label{app:threshold}

We simulate the RHG lattice of Sec.~\ref{sec:estimate} on $L\times L\times L$ unit cells with periodic boundaries. As in Sec.~\ref{sec:estimate}, every measured node carries its own displacement and those of its four neighbours, so the errors of neighbouring nodes are correlated. We decode the primal syndrome by minimum-weight matching~\cite{higgott2025}, using the analog information of each outcome~\cite{fukui2018},
\begin{equation}\label{eq:analog_weight}
    w = \frac{\pi-2\sqrt\pi\,\abs{\delta}}{10\,\sigma^2},
\end{equation}
where $\delta$ is the distance of the outcome to the nearest multiple of $\sqrt\pi$. The decoder uses this information, but not the correlations between neighbouring nodes that the CZ gates create. A sample fails when the flips left after the correction close into a loop around the periodic lattice, in any of the three directions, which flips the encoded qubit. The fraction of failed samples is the logical error per qubit and step at $d_{\rm c}=L$.

\begin{figure*}[tbp]
    \centering
    \includegraphics[width=\linewidth]{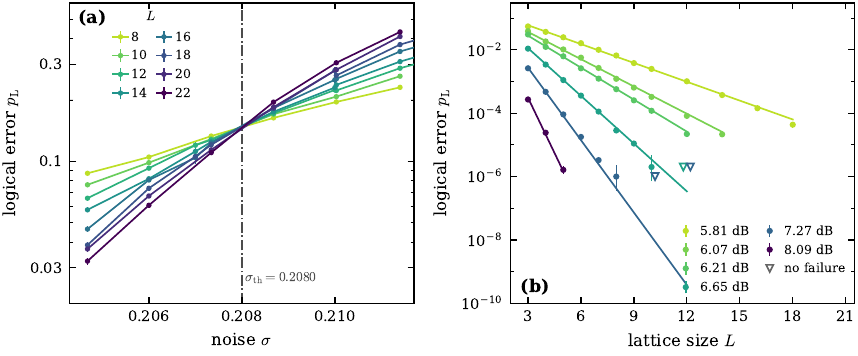}
    \caption{Logical error per qubit and step of the RHG lattice. (a) Near threshold, against the noise for $L=8$ to 22, with the crossing at $\sigma_{\rm th}$. (b) Against $L$ at six noise levels across the designs of Table~\ref{tab:resource_designs}, with the fit of Eq.~\eqref{eq:logical_error} (lines).}
    \label{fig:app_threshold}
\end{figure*}
The curves of different sizes cross at $\sigma_{\rm th}=0.2080$ (Fig.~\ref{fig:app_threshold}(a)). Below threshold the logical error falls exponentially with the size, and even and odd sizes lie on one line (Fig.~\ref{fig:app_threshold}(b)).

We fit Eq.~\eqref{eq:logical_error} to the 73 points with $\xi_{\rm dB}\ge5.48$~dB, at sizes 3 to 18, by maximum likelihood on the number of failures, with $\sigma_{\rm th}$ fixed at the crossing. For rounded outcomes the exponent would be $(d_{\rm c}+1)/2$, the number of flips that a logical error needs. With the analog weights the error falls faster with the size, and we fit both the slope $\beta$ and the offset $\gamma$ of the exponent. We find $\beta=2.4$. For the 57 points with at least five failures, the simulated logical error differs from the fit by about 10\% in root mean square, and by at most 35\% of the fit.

\bibliography{references}

\end{document}